\documentclass[twocolumn]{aastex7}
\usepackage{verbatim}
\usepackage{multirow}
\usepackage{enumerate}
\usepackage{amssymb} 
\usepackage{longtable}
\usepackage{multirow}
\usepackage{caption}
\usepackage{subcaption}
\usepackage{xcolor}
\usepackage{amsmath}
\definecolor{new_color}{HTML}{CF0000}
\definecolor{new_green}{HTML}{e69b1c}

\usepackage{rotating}
\usepackage{booktabs}
\usepackage{makecell}
\shorttitle{Variability of Substellar Worlds in Orion}
\shortauthors{McCarthy et al. }

\begin{document}

\title{Storms are Brewing in Orion: A First Look at Variability Results from a Sample of Young Substellar Worlds}

\correspondingauthor{Allison M. McCarthy}
\email{amccarthyastro@gmail.com}

\author[0000-0003-2015-5029]{Allison M. McCarthy}
\affiliation{School of Physics, Trinity College Dublin, The University of Dublin, Dublin 2, Ireland}
\email{mccara45@tcd.ie}

\author[0000-0002-9521-9798]{Mary Anne Limbach}
\email{mlimbach@umich.edu}
\affiliation{Department of Astronomy, University of Michigan, Ann Arbor, MI 48109, USA}

\author[0000-0001-7246-5438]{Andrew Vanderburg}
\email{}
\affiliation{Center for Astrophysics, Harvard \& Smithsonian, 60 Garden Street, Cambridge, MA 02138, USA}

\author[0000-0003-0489-1528]{Johanna M. Vos}
\affiliation{School of Physics, Trinity College Dublin, The University of Dublin, Dublin 2, Ireland}
\email{johanna.vos@tcd.ie}

\author[0009-0008-9086-8095]{Merle A. Schrader}
\affiliation{School of Physics, Trinity College Dublin, The University of Dublin, Dublin 2, Ireland}
\email{schradem@tcd.ie}

\author[0000-0001-8170-7072]{Daniella Bardalez Gagliuffi}
\affiliation{Department of Physics \& Astronomy, Amherst College, 25 East Drive, Amherst, MA 01002, USA}
\email{dbardalezgagliuffi@amherst.edu}

\author[0000-0003-1863-4960]{Matthew De Furio}
\affiliation{Department of Astronomy, The University of Texas at Austin, 2515 Speedway, Stop C1400, Austin, TX 78712, USA}
\email{defurio@utexas.edu}

\author[0000-0002-9792-3121]{Evert Nasedkin}
\affiliation{School of Physics, Trinity College Dublin, The University of Dublin, Dublin 2, Ireland}
\email{nasedkin@@tcd.ie}

\author[0000-0001-8943-9148]{Reza Ashtari}
\affiliation{Johns Hopkins APL, 11100 Johns Hopkins Rd, Laurel, MD 20723, USA}
\email{reza.ashtari@jhuapl.edu}

\author[orcid=0009-0002-2901-8661]{Kaylee Barrera}
\email{kbarrera@fas.harvard.edu}
\affiliation{Center for Astrophysics, Harvard \& Smithsonian, 60 Garden Street, Cambridge, MA 02138, USA}

\author[0000-0003-4557-414X]{Kyle Franson}
\altaffiliation{NHFP Sagan Fellow}
\affiliation{Department of Astronomy \& Astrophysics, University of California, Santa Cruz, Santa Cruz, CA 95064, USA}
\affiliation{Department of Astronomy, University of Michigan, Ann Arbor, MI 48109, USA}
\email{kfranson@ucsc.edu}

\author[0009-0004-7835-3356]{Matson Garza}
\email{mgarza@fas.harvard.edu}
\affiliation{Center for Astrophysics, Harvard \& Smithsonian, 60 Garden Street, Cambridge, MA 02138, USA}

\author[orcid=0009-0000-5553-3291]{Maggie Ju}
\affiliation{Department of Physics, University of Wisconsin--Madison, 1150 University Avenue, Madison, WI 53706, USA}
\affiliation{Wisconsin Center for Origins Research, University of Wisconsin--Madison, 475 N Charter St, Madison, WI 53706, USA}
\email{mju22@wisc.edu}

\author[0009-0008-5864-9415]{Brooke Kotten}
\affiliation{Department of Astronomy, University of Michigan, Ann Arbor, MI 48109, USA}
\email[]{bkotten@umich.edu}

\author[orcid=0000-0001-7493-7419]{Melinda Soares-Furtado}
\affiliation{Department of Physics, University of Wisconsin--Madison, 1150 University Avenue, Madison, WI 53706, USA}
\affiliation{Wisconsin Center for Origins Research, University of Wisconsin--Madison, 475 N Charter St, Madison, WI 53706, USA}
\affiliation{Department of Astronomy,  University of Wisconsin--Madison, 475 N.~Charter St., Madison, WI 53706, USA}
\email{mmsoares@wisc.edu}

\begin{abstract}

Temporal observations of substellar worlds are a powerful probe of their rotation and atmospheric processes. For young substellar objects, variability can arise from rotational modulation of atmospheric structures or from other sources, and distinguishing between these mechanisms is necessary before using variability to measure rotation. We present a population-level analysis of near-IR variability from JWST GO 8155 at 1.6 and 2.5 $\mu$m for substellar objects in the $\sim$1 Myr Orion Nebula Cluster. The complete survey captures $\sim$250 unsaturated light curves, but in this ``first look" paper, we focus on sources with dual-band monitoring (36 sources) and single-band targets of interest (15 additional sources). In the dual-band sample, 29 objects have detectable variability including objects with estimated masses as low as 2.9$M_{\textrm{Jup}}$. We find that 14 of those 29 have periodic variability signatures that could be attributed to rotationally modulated variability. Their inferred periods span from tens to hundreds of hours with peak-to-peak amplitudes from $<$1\% to tens of percent. We fit the mass-period relation to sources nearly an order of magnitude less massive than previous studies and find tentative evidence of a positive relation. Together, these results show that variability is common in the planetary-mass regime at an age of $\sim1$\,Myr, when rotational modulation, magnetic or accretion-driven processes, and circum-substellar material can produce complex and diverse substellar light curves. Longer continuous monitoring is needed to robustly constrain rotation periods and investigate the evolution of atmospheric variability in the youngest planetary-mass objects and brown dwarfs.

\end{abstract}

\keywords{\uat{Time domain astronomy}{2109} --- \uat{Free-floating planets}{549} --- \uat{Brown dwarfs}{185} --- \uat{Atmospheric variability}{2119} --- \uat{Young star clusters}{1833} }

\section{Introduction}\label{sec:intro}

Time-resolved observations of substellar objects have revealed a wealth of information about their rotation, atmospheric structure, and evolution. Among the roughly 100 previously known variable substellar objects, the predominant source of variability is quasi-periodic or periodic in nature due to atmospheric structures that rotate in and out of view. These structures include clouds \citep[e.g.][]{Radigan2014}, hot spots \citep[e.g.][]{RobinsonMarley2014, McCarthy2025, Nasedkin2025}, star spots \citep[e.g.][]{Croll2016starspot,Otoole2026}, and aurorae \citep{Hallinan2015}. Because different wavelengths can probe different atmospheric depths (and thus pressure levels), simultaneous monitoring in multiple spectral bands can identify variability arising from discrete structures at different levels in the atmosphere \citep{Buenzli2012,Yang2016,McCarthy2024}, providing three-dimensional information about these worlds and their atmospheric phenomena \citep{Buenzli2012, Apai2013,2014ApJ...782...77B,Zhou2022,Biller2024}.

Recent JWST observations have further demonstrated the power of time-resolved monitoring to characterize the physical mechanisms driving variability. Initial observations of individual benchmark substellar objects have detected wavelength-dependent light curve features attributed to distinct atmospheric pressure levels, clouds, hot spots, and specific molecular opacities \citep[e.g.][]{Biller2024,McCarthy2025,Chen2025,Nasedkin2025,2025ApJ...993..237A,2025AJ....170..289A,2026ApJ...997..136O,2026arXiv260726182S}. JWST has also detected, for the first time, rotationally modulated variability from a directly imaged exoplanet at a star-planet separation comparable to that of Saturn \citep{2026arXiv260713133Z}. These observations demonstrate the power of JWST to connect photometric variability to atmospheric and physical structure. However, they have generally focused on individual objects or small samples. As a result, the dependence of variability amplitude, morphology, and rotation period on mass, age, and environment remains poorly constrained.

Moreover, most variability studies have focused on objects older than 10 Myr, for which rotating atmospheric features are generally the dominant source of photometric modulation. At the youngest ages, this interpretation becomes considerably more complex. Very young substellar worlds are still hot and inflated from formation, and their variability can arise from physical processes beyond the atmosphere itself. Accretion-powered hot spots, magnetically driven features, and occultation by circum-substellar dust and disk material can all produce photometric modulation, including the ``dipper'' light curves observed in young populations \citep{Scholz2009,2010ApJS..191..389C,2011ApJ...733...50M,Cody2014}. Consequently, identifying the physical origin of variability is particularly important at these ages: if the modulation is produced by a feature on the object that rotates in and out of view, its periodicity can trace the object's rotation period (or one of its harmonics), whereas variability arising from accretion, magnetic activity, or circum-substellar material does not necessarily trace rotation. Disentangling these mechanisms is therefore a prerequisite for using variability to measure the rotational properties of the youngest substellar objects.

Rotation periods provide a particularly valuable probe of substellar evolution because brown dwarfs and planetary-mass objects cool and contract after formation, causing them to spin up if angular momentum is conserved \citep[e.g.][]{Bryan2020}. Interactions with the circum-substellar disk may modify this evolution at the youngest ages \citep{2009A&A...502..883R,2019ApJ...872..159M}. Recent work combining spin measurements across the planetary-mass and brown dwarf regimes finds evidence for distinct angular-momentum evolution tracks, with lower-mass objects retaining higher specific angular momentum at a given age \citep{Hsu2026}. Measuring the distribution of rotation periods within a single coeval population can therefore constrain the initial spin distribution of substellar objects and how that distribution evolves as objects contract. Young populations are particularly valuable in this context because they provide a snapshot of the initial conditions from which later rotational evolution proceeds. A uniform survey of a coeval population is therefore needed to place detailed studies of individual atmospheres into an evolutionary and population-level context.

The Orion Nebula Cluster (ONC) provides an exceptional laboratory for such a study \citep{2010ApJ...722.1092D,2020ApJ...896...79R}. Its central region surrounding the Trapezium star cluster contains a dense, young ($\sim1$ Myr) population spanning low-mass stars, brown dwarfs, and free-floating planetary-mass objects. At $\sim1$ Myr, the objects in this sample are substellar by mass but remain hot and inflated, with spectral types spanning the late-M to L-dwarf range. As they cool and contract, these worlds will evolve into the field-age L-, T-, and Y-dwarf populations \citep{2024ApJ...975..162L,2025ApJ...994...64M}. The planetary-mass objects in the ONC are simultaneously analogs of young giant planets in mass, age, effective temperature, and surface gravity \citep{2015ApJ...813L..23B,Faherty2016} (but unlike bound planets can be monitored without contamination from a nearby host star) while also extending into the temperature regime of young low-mass stars. Their rotation periods therefore provide a population-level anchor for studying the earliest angular-momentum evolution of planetary-mass objects and brown dwarfs, and for connecting young planetary-mass objects to the older field population \citep{Allers2016,Scholz2018MassPeriod,Bryan2020,Vos2022}.

In addition to its scientific value, the ONC offers several observational advantages for population-level variability studies. Due to the high stellar density of the ONC, JWST NIRCam can simultaneously monitor dozens of sources within a single pointing, enabling precision variability studies across a coeval substellar population \citep[e.g.][]{2001AJ....121.3160C,2009A&A...502..883R,2011ApJ...733...50M,2012AJ....144..192M,2015AJ....150..132R}. Previous optical and near-infrared monitoring of this region has reached the brown dwarf regime, but generally lacked the sensitivity required for high-precision monitoring of the lowest-mass brown dwarfs ($\lesssim40\,M_{\rm Jup}$) and planetary-mass objects (generally accepted to be objects $<13\,M_{\rm Jup}$). The observations presented here substantially expand this parameter space in cadence, duration, precision, wavelength coverage, and source mass, monitoring hundreds of objects and reaching sensitivity to objects with masses as low as $2\,M_{\mathrm{Jup}}$ (\textcolor{blue}{Limbach et al. 2026}).

Here, we present the variability analysis of the GO~8155 light curve sample obtained from 36~hr of NIRCam monitoring in the F250M and F162M bands over a $\sim$65 hr baseline. We identify variable sources, measure their variability amplitudes and periods, and investigate how these properties depend on source characteristics. We also characterize sources independently identified as flaring objects (by \textcolor{blue}{Ju et al. 2026}, Section \ref{sec:flares}) or hosts of candidate transit-like events (by \textcolor{blue}{Ashtari et al. 2026} and \textcolor{blue}{Kotten et al. 2026}, Section \ref{sec:transits}). Because atmospheric structure, magnetic activity, accretion, and circum-substellar material can all produce photometric modulation at this extremely young age, we assess whether individual variability signals are consistent with rotational modulation or are more likely to arise from other mechanisms. The resulting light curves and periods expand the sample of known variable substellar objects while providing a first population-level view of variability across the planetary-mass and brown dwarf regimes at $\sim1$ Myr.

In this first-look paper, we focus on the well-characterized dual-band sample in the region surrounding the Trapezium. This region is $\sim$1 Myr, generally has low extinction, and the dual-band observations provide additional leverage for identifying and characterizing variable sources. Section \ref{sec:observations} provides an overview of the observations and data reduction, which are described in greater detail by \textcolor{blue}{Limbach et al. 2026}. Section \ref{sec:methods} describes our fitting and classification procedure, and Section \ref{sec:population} presents the variability properties of the dual-band sample. The F250M-only observations also contain objects exhibiting dipper-like behavior (\textcolor{blue}{Garza et al. 2026}), flares (\textcolor{blue}{Ju et al. 2026}), and candidate transiting secondary companions (STORM 58; \textcolor{blue}{Ashtari et al. 2026, Vanderburg et al. 2026}) and other transiting candidates (\textcolor{blue}{Kotten et al. 2026}). Section \ref{sec:Ooi} provides supporting variability analysis of these objects of interest in other papers within {\it The First JWST Monitoring of the Orion Nebula Cluster} Focus Issue. We discuss the broader implications of the sample in Section \ref{sec:Discussion} and conclude in Section \ref{sec:Conclusion} with the main results, future work, and next steps for understanding the variability and rotational evolution of this young substellar population.

\section{Observations and Data Reduction}\label{sec:observations}

A complete description of the observations, source catalog construction, photometric extraction, and data reduction for the \textit{Storms are Brewing in the ONC} program can be found in \textcolor{blue}{Limbach et al. 2026}. We provide a summary of the observations and reduction steps that are relevant to the variability analysis presented here.

The \textit{Storms are Brewing in the ONC} Program \citep[GO 8155 -- ][]{StormsarebrewingJWSTLimbach} observed a region of the Orion Nebula Cluster between 2025 September 24 and 2025 September 28. The observations consisted of two continuous monitoring segments of approximately 18~h each, referred to throughout this work as Visit~1 and Visit~2. The visits were separated by an observing gap of 29.5~h, measured from the end of Visit~1 to the start of Visit~2. The total temporal baseline, measured from the first exposure of Visit~1 to the final exposure of Visit~2, was $\sim$65~h. 

The observations were obtained simultaneously with the F162M ($\lambda_{\rm c}=1.627\,\mu$m; 1.542--1.713\,$\mu$m) and F250M ($\lambda_{\rm c}=2.503\,\mu$m; 2.412--2.595\,$\mu$m) filters using JWST/NIRCam. The \texttt{FULLP} time-series subarray was used with the \texttt{RAPID} readout pattern and five groups per integration, corresponding to an integration time of 54~s. The \texttt{FULLP} subarray provides fields of view of $64''\times64''$ in F162M and $128''\times128''$ in F250M. Consequently, F162M covers only one quadrant of the larger F250M field, and only a subset of the F250M sources were observed in both filters. The region with dual-band coverage includes the Trapezium cluster. The field layout is shown in Figure~2 of \textcolor{blue}{Limbach et al. 2026}.

The source catalog contains 252 unsaturated light curves in F250M and 53 unsaturated light curves in F162M. We restrict the analysis to (1) the 36 objects that were observed in both filters (F162M+F250M) and (2) single-band (F250M only) light curves of targets of interest. The dual-band sample lies in the Trapezium region. The saturated sources require further reduction and, as such, are excluded from the present analysis and will be considered separately in subsequent work.

Light curves were produced using the Orion MoonGazer (OMG) pipeline described in \textcolor{blue}{Limbach et al. 2026} (\textcolor{blue}{Ashtari et al.} provides a comparison of our custom OMG data reduction pipeline to other pipelines, such as \texttt{Eureka!}, demonstrating optimal performance from OMG for this sample). The pipeline extracts background-subtracted aperture photometry from the NIRCam time-series images, identifies and corrects flagged detector pixels and removes residual instrumental trends using measurements of the source position and point-spread function (PSF) shape. The two visits were reduced independently and then placed on a common relative flux scale using PSF-fit photometry. The final light curves have a median point-to-point scatter of approximately 4.5~ppt at the native 54~s integration time, with the central 50\% of the sample spanning approximately 3--8~ppt.

\section{Methods}\label{sec:methods}

\begin{figure*}
    \centering
    \includegraphics[width=0.9\linewidth]{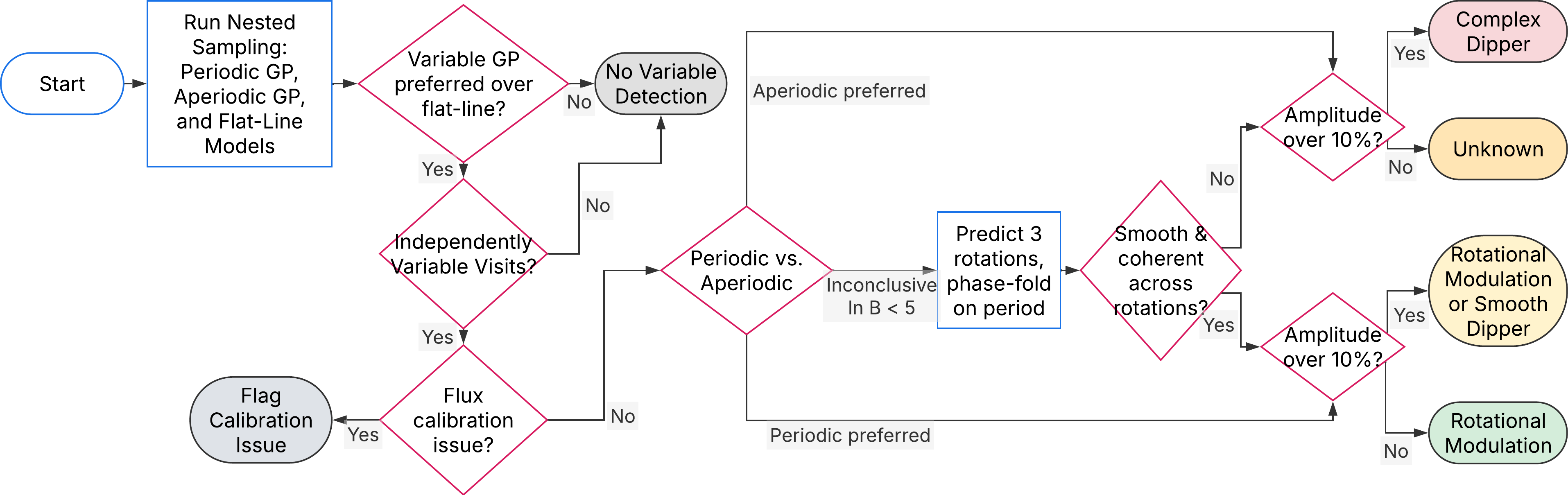}
    \caption{Decision chart used to classify the variability of the surveyed light curves.}
    \label{fig:flowchart}
\end{figure*}

We used a multi-step approach to determine if an object is variable, if the variability is periodic, and if the periodic variability could reasonably be attributed to variations in the atmosphere of the object as opposed to variations from other sources (such as a circum-substellar disk).
A flow chart showing the complete approach is shown in Figure \ref{fig:flowchart}.

First, we assessed whether a source was variable by comparing the Bayesian evidence of a Gaussian process (GP) model and a constant-flux model using dynamic nested sampling implemented in \texttt{DYNESTY} \citep{Speagle2020DynamicNestedSampling,Skilling2004DynamicNestedSampling,Higson2019DynamicNestedSampling}. The sampler was initialized with 500 live points and an initial stopping criterion of $\Delta\ln Z=0.01$, where $Z$ is the Bayesian evidence. For each object, for each filter, and for each visit, the photometric uncertainty was calculated using the point-to-point scatter of the light curve as described by:
$$\sigma = \frac{1.48}{\sqrt{2}}*\textrm{median}(|f_{i+1}-f_{i}|).$$ The data were then binned using a bin size of 25, corresponding to $\sim$25 minutes, which was much shorter than the expected rotation period of these young objects \citep[$\sim$ 1 Myr, e.g.][]{Vos2022}. The standard error was calculated for each binned point. After the data were binned, any transient events -- transit-like features (identified in \textcolor{blue}{Ashtari et al. 2026} and \textcolor{blue}{Kotten et al. 2026}) and flares (identified in \textcolor{blue}{Ju et al. 2026}) -- discussed in Sections \ref{sec:transits} and \ref{sec:flares}, were masked. This ensured that the GP only models the underlying variability of the object. Once the transient events were masked (if necessary), the data were normalized.

To model the variability and determine whether the variability is periodic or aperiodic, we use two kernels -- the 
\texttt{RotationTerm} kernel and the \texttt{Matérn 3/2} kernel, both from \texttt{celerite2} \citep{celerite2,celerite1}. Both kernels use an added jitter term to capture any noise not captured by the point-to-point scatter estimate. We also allow for a small flux offset between visits, which is described in Appendix \ref{Offsets}. The flux offset allows for inaccurate, source-dependent flux calibration between visits to be addressed. These parameters are shown in Tables \ref{tab:periodicpriors} and \ref{tab:aperiodicpriors}. 

The RotationTerm kernel  is a mixture of two simple harmonic oscillators and has been used in the past to model substellar variability \citep[i.e.][]{Vos2022,McCarthy2024}.

The \texttt{RotationTerm} kernel is described by:
\begin{multline}
    S(\omega) = \sqrt{\frac{2}{\pi}} \frac{S_1 \omega_1^4}{(\omega^2 - \omega_1^2)^2 + \omega_1^2 \omega^2 / Q_1^2}
\\
+ \sqrt{\frac{2}{\pi}} \frac{S_2 \omega_2^4}{(\omega^2 - \omega_2^2)^2 + \omega_2^2 \omega^2 / Q_2^2}
\end{multline}
where $\omega_1 = \frac{4\pi Q_1}{P\sqrt{4Q_1^2-1}}$ is the fundamental rotation frequency, $\omega_2 = \frac{8\pi Q_2}{P\sqrt{4Q_2^2-1}}$ is its first harmonic, $Q_1$ ($Q_1 = \frac{1}{2}+Q_0 + dQ$) and $Q_2$ ($Q_2 = \frac{1}{2}+Q_0$) are the quality factors of each oscillator component, and $S_1$, $S_2$ are the power spectral density normalization parameters. The mixing fraction, $f$, controls the relative amplitude of the harmonic component: $S_1 = \frac{\sigma^2}{(1+f)\omega_1Q_1}$ and $S_2 = \frac{f\sigma^2}{(1+f)\omega_2Q_2}$ where $\sigma$ is the overall standard deviation of the process \footnote{More details can be found at https://celerite2.readthedocs.io}. 

We set several priors, shown in Table \ref{tab:periodicpriors}. The priors were generally left broad to ensure that we did not prohibit the exploration of a potential parameter space. The one exception to this is the mean of the model, which, since the data are normalized, has a tight Gaussian around 1. 

For dual-band sources, we fit the F162M and F250M light curves simultaneously for the periodic kernel using a single nested sampling run. In these cases a further uniform prior was set, requiring the period inferred from both light curves to be similar (within 10\% in log-space, shown in Table \ref{tab:periodicpriors}). Fitting both filters simultaneously with a coupled period follows the reasonable expectation that substellar rotation produces variability at roughly the same period in both bands. This joint-fit technique also provides the advantage that the two filters can mutually constrain the period even when one filter has a signal-to-noise ratio lower than the other.  

\begin{table*}
\centering
\caption{\textbf{Periodic} GP Model Parameters and Priors}
\label{tab:periodicpriors}
\begin{tabular}{lll}
\hline
Parameter & Description & Prior \\
\hline

\multicolumn{3}{l}{\textit{Per-filter parameters (F162M / F250M)}} \\
$\mu$ & Mean flux & $\mathcal{N}(1.0, 0.01)$  \\
$\log P$ & Reference log period &
$\mathcal{U}(\log 1, \log 1000)$  \\
$\log \sigma$ & Log amplitude scale & $\mathcal{U}(-10, 5)$ \\
$\log Q_0$ & Log quality factor & $\mathcal{U}(\log 1, \log 10)$ \\
$\log dQ$ & Log quality factor difference & $\mathcal{U}(\log 10, \log 10000)$  \\
$\log f$ & Log mixing fraction & $\mathcal{U}(-10, 0)$ \\
$\log \sigma_j^2$ & Log jitter variance & $\mathcal{U}(-15, \log 0.05^2)$ \\
$\delta_\mathrm{flux}$ & Inter-visit flux offset & $\mathcal{N}(0, 0.012)$ \\

\hline
\multicolumn{3}{l}{\textit{Joint dual-band Fit}} \\
$\delta_{\log P}$ & Log period offset (F250M$-$F162M) &
$\mathcal{U}(-0.1, 0.1)$ \\

\hline
\end{tabular}
\tablecomments{The dual-band model uses correlated period priors, with
$\log P_{250}=\log P_{162}+\delta_{\log P}$.
All logarithms are natural. }
\end{table*}

The Matérn-3/2 kernel models correlated, non-periodic variability. This kernel provides an alternative for assessing whether observed variability is better described by a correlated, non-periodic process rather than periodic rotational modulation.

The Matérn-3/2 kernel is described by its covariance function:

\begin{equation}
k(\tau) = \sigma^2 \left(1+\frac{\sqrt{3}|\tau|}{\rho}\right)
\exp\left(-\frac{\sqrt{3}|\tau|}{\rho}\right)
\end{equation}

where $\tau$ is the difference in time between two binned points, $\sigma$ is the standard deviation of the correlated GP, and $\rho$ is the characteristic correlation timescale. 

We fit the F162M and F250M light curves independently (as opposed to the joint period fit for the periodic light curves) using the Matérn-3/2 kernel, allowing the amplitude and correlation timescales to vary between filters. We show our GP parameter priors in Table \ref{tab:aperiodicpriors}. As with the the periodic GP priors, these priors were noninformative with the exception of the mean of the model, which has a Gaussian prior centered at 1.

\begin{table*}
\centering
\caption{Aperiodic GP Model Parameters and Priors}
\label{tab:aperiodicpriors}
\begin{tabular}{lll}
\hline
Parameter & Description & Prior \\
\hline

\multicolumn{3}{l}{\textit{Per-filter parameters (F162M / F250M)}} \\
$\mu$ & Mean flux & $\mathcal{N}(1.0, 0.01)$ \\
$\log \sigma$ & Log covariance amplitude & $\mathcal{U}(-10, 5)$ \\
$\log \rho$ & Log correlation timescale (hours) &
$\mathcal{U}(\log 0.1, \log 1000)$ \\
$\log \sigma_j^2$ & Log jitter variance &
$\mathcal{U}(-15, \log 0.05^2)$ \\
$\delta_\mathrm{flux}$ & Inter-visit flux offset &
$\mathcal{N}(0, 0.012)$ \\

\hline
\end{tabular}
\tablecomments{The F162M and F250M light curves are modeled using independent Matérn-3/2 Gaussian processes, with independent amplitude, correlation timescale, jitter variance, and inter-visit flux offset parameters. All logarithms are natural.}
\end{table*}

After modelling the variability using both GP kernels, we then compare the Bayesian evidence of a periodic model, aperiodic model and non-variable model for each light curve. The non-variable (flat-line) model uses the same flux-offset term, as well, to prevent a flux offset between visits from causing an unrealistic preference for a variable light curve. It also includes the same jitter term to capture any noise that is underestimated by our calculated errors. We used a detection threshold of $\mathrm{ln}B>5$, which corresponds to $\sim$150:1 odds, to determine which GP variability model is preferred, and if either is preferred over a flat line \citep{kass1995bayes}. If either GP model was preferred over the non-variable model, the object was marked as variable.

Our next step was to determine whether the observed variability could be due to a flux-calibration issue between ``visits". We flagged targets that do not show variability within either visit (i.e. if both visits individually would be classified as non-variable), determined by comparing a polynomial fit to a constant flux model using the Bayesian Information Criterion. In these cases, where any perceived ``variability" was due to poor flux calibration between visits, and only poor flux calibration,we did not identify these objects as variable. However, in some cases, each ``visit'' was variable, but there was still a large flux offset between each visit. If the inter-visit offset was greater than 10 times the variability amplitude within either visit, we marked the object as variable, but we chose not to report periods, amplitudes, or potential causes of variability for the object. The large flux offset between the visits meant that the measured period and amplitude were not accurate, and thus could not be used to determine the potential cause of variability. It is possible to fit each visit independently, but because our periods are almost always longer than one visit, and often longer than the entire $\sim$65 h baseline, inferring a period, amplitude, or cause of variability from a single visit provides little useful constraints.

For the light curves that are identified as variable (i.e. either or both of the variable GP kernels are preferred over the non-variable model by $\mathrm{ln}B>5$) and are without a flux calibration issue, we compare the two GP kernels to determine if the variability is periodic or aperiodic using the same threshold of $\mathrm{ln}B>5$. For some light curves, the comparison between the aperiodic and periodic GP kernels has $\mathrm{ln}B<5$, so we visually inspect these light curves to refine the classification of the light curves through a secondary metric. 

In each case where there is no strong preference between the periodic and aperiodic models, we use the periodic GP to predict the light curve across three rotations based on the best-fit period for each band. We then phase-fold the periodic light curve over the best-fit period for each band, and assess if the light curve is ``coherent" across consecutive rotations. Although some slight variations are possible from rotation to rotation, we do not expect the light curve to drastically change shape or structure between rotations. Furthermore, we expect ``smooth" light curves, that is, we do not expect rapid changes in flux on a timescale much shorter than the underlying large-scale (rotational) modulation. We do not expect sharp peaks or troughs, cusps, or other derivative discontinuities in the light curves dominated by atmospheric variability. Such sharp features or quick changes in flux are difficult to attribute to rotationally modulated variability, since the gradual change of an atmospheric structure rotating into view would produce smooth variations in the disk-integrated flux.  Finally, we consider the amplitude of the light curve. Dipper stars typically have jagged light curves, but occasionally can present as smooth light curves. In cases of both high-amplitude variability (defined as the best-fit light curve with peak-to-trough amplitude $\geq 10\%$ in either band following \citealt{Hedges2018Dipper10percent}) and periodic variability, we state that the variability could be consistent with rotationally modulated variability (since some substellar objects are known to have exceptionally large amplitude variability such as VHS 1256b, \citealt{Zhou2022}, and 2MASS 2139+0220, \citealt{Radigan20122M2139}) but may instead be caused by ``smooth dipper" behavior (dipper sources are further explored in \textcolor{blue}{Garza et al. 2026}). The 10\% threshold for ``dipper" classification is based on optical studies of stellar sources. The amplitude of true ``dipper" sources in this population may be different due to the wavelength of observation, substellar masses, and its exceedingly young age. However, given the little observational precedence there is for brown dwarf dippers  (two were found in \citet{Scholz2015}), and the complete lack of planetary-mass dippers, we adopt the 10\% threshold, not just in this work, but across this paper series.

Throughout this paper, in the tables and figures, we report both the posterior median and maximum a posteriori (MAP; best-fit) values for the periods (of periodic light curves) and variability amplitudes. The median periods are derived from the posterior distributions obtained through nested sampling, while the median amplitudes are calculated from the peak-to-peak variations of 100 randomly drawn posterior GP models across the baseline of observation for aperiodic sources and periodic sources with periods longer than the baseline. For periodic sources with periods less than the baseline, we report the maximum peak to trough amplitude from one rotation. The MAP periods are determined from the parameter values corresponding to the maximum posterior probability, while the MAP amplitudes are calculated from the peak-to-peak variations of the corresponding GP models across the baseline of observation for aperiodic sources and periodic sources with periods longer than the baseline. For periodic sources with periods less than the baseline, we report the maximum peak to trough amplitude from one rotation. The uncertainties reported for the median values correspond to the 16th and 84th percentiles of their respective posterior distributions. Values in the tables are reported to two decimal places to retain meaningful errors on the measurements with the smallest errors, but are reported to one decimal place in the figures to have readable text. Apparent discrepancies between the tables and figures can appear if the hundredths place in the full unrounded value is four, followed by an integer equal to or greater than five in the thousandths place.

\section{Results}

\subsection{Classification and Periods for dual-band Sources}\label{sec:population}

\begin{sidewaystable*}
\centering
\caption{Variability Results for dual-band Sample}
\label{tab: Var Results Dual}

\scriptsize
\setlength{\tabcolsep}{2.0pt}
\renewcommand{\arraystretch}{1.25}

\begin{tabular}{lcccccccccccccc}
\toprule
STORM & Mass & $T_\mathrm{eff}$ & Var. & $N_{\rm var}$ & $\ln B_{\rm P/F}$ & $\ln B_{\rm A/F}$ & $\ln B_{\rm P/A}$ & Model & $P_{162}$ & $P_{250}$ & $A_{162}$ & $A_{250}$ & Class & Notes \\
 & (M$_\mathrm{Jup}$) & (K) &  &  &  &  &  &  & (hr) & (hr) & (\%) & (\%) &  &  \\
\midrule

54 & $8.73^{+6.32}_{-4.84}$ & $2267^{+223}_{-538}$ & N & -- & $-2.3$ & $-1.8$ & $-0.5$ & \textbf{F} & -- & -- & -- & -- & -- & -- \\
55 & $20.24^{+40.48}_{-6.60}$ & $2585^{+270}_{-123}$ & Y & 4 & $229.4$ & $237.0$ & $-7.6$ & \textbf{A} & -- & -- & $8.69^{+1.17}_{-1.25}(8.59)$ & $9.22^{+1.05}_{-1.28}(9.48)$ & U & f \\
56 & -- & -- & N & -- & $-1.3$ & $-1.4$ & $0.1$ & \textbf{F} & -- & -- & -- & -- & -- & -- \\
57 & $45.73^{+57.52}_{-31.44}$ & $2795^{+136}_{-320}$ & Y & 4 & $277.4$ & $275.1$ & $2.3$ & \textbf{P} & $65.01^{+7.25}_{-5.04}(60.73)$ & $64.91^{+6.98}_{-5.14}(62.94)$ & $>5.92^{+1.12}_{-0.88}(5.24)$ & $>4.83^{+0.78}_{-0.79}(4.43)$ & RM & -- \\
58 & $6.77^{+2.76}_{-2.64}$ & $2035^{+283}_{-53}$ & Y & 4 & $25.6$ & $35.1$ & $-9.5$ & \textbf{A} & -- & -- & $1.43^{+0.22}_{-0.09}(1.46)$ & $2.84^{+0.30}_{-0.19}(2.74)$ & U & t \\
59 & $14.44^{+9.03}_{-8.01}$ & $2517^{+86}_{-435}$ & N & -- & $-2.8$ & $-2.8$ & $0.0$ & \textbf{F} & -- & -- & -- & -- & -- & -- \\
60 & $28.81^{+12.56}_{-11.39}$ & $2659^{+115}_{-107}$ & Y & 4 & $393.4$ & $398.4$ & $-5.0$ & \textbf{A} & -- & -- & $11.50^{+1.06}_{-0.79}(11.15)$ & $12.65^{+1.06}_{-1.13}(11.74)$ & CD & -- \\
61 & $122.54^{+72.28}_{-62.53}$ & $2974^{+211}_{-121}$ & Y & 4 & $73.3$ & $72.7$ & $0.6$ & \textbf{P} & $380.25^{+188.90}_{-118.79}(250.70)$ & $379.34^{+186.61}_{-117.12}(269.52)$ & $>0.78^{+0.12}_{-0.12}(>0.82)$ & $>0.94^{+0.12}_{-0.12}(>1.03)$ & RM & -- \\
62 & $32.36^{+14.52}_{-23.68}$ & $2696^{+104}_{-432}$ & Y & 4 & $332.7$ & $332.3$ & $0.4$ & \textbf{P} & $35.77^{+31.30}_{-2.52}(35.45)$ & $34.30^{+31.34}_{-2.39}(32.25)$ & $10.45^{+1.94}_{-0.62}(11.25)$ & $5.46^{+1.58}_{-0.82}(4.88)$ & RM/SD & -- \\
63 & $8.19^{+3.19}_{-2.68}$ & $2204^{+206}_{-138}$ & Y & 2 & $9.9$ & $7.6$ & $2.3$ & \textbf{P} & -- & $37.11^{+3.44}_{-2.43}(21.35)$ & -- & $1.18^{+0.25}_{-0.20}(0.85)$ & RM & -- \\
64 & $37.18^{+22.59}_{-20.70}$ & $2747^{+104}_{-230}$ & Y & 4 & $440.3$ & $441.0$ & $-0.6$ & \textbf{A} & -- & -- & $14.55^{+0.98}_{-1.07}(15.03)$ & $12.47^{+1.01}_{-1.01}(12.47)$ & CD & -- \\
65 & $49.20^{+13.40}_{-25.70}$ & $2753^{+113}_{-128}$ & Y & 4 & $227.3$ & $231.2$ & $-3.9$ & \textbf{A} & -- & -- & $5.88^{+0.62}_{-1.08}(5.45)$ & $4.56^{+0.75}_{-0.73}(4.24)$ & U & f \\
66 & $24.28^{+11.05}_{-10.35}$ & $2631^{+103}_{-164}$ & Y & 4 & $507.1$ & $502.1$ & $5.0$ & \textbf{P} & $77.71^{+11.65}_{-11.00}(73.22)$ & $78.50^{+11.61}_{-10.62}(74.56)$ & $>22.49^{+0.01}_{-0.01}(>22.48)$ & $>15.76^{+1.05}_{-1.05}(>17.15)$ & RM/SD & -- \\
67 & $24.98^{+6.24}_{-6.32}$ & $2641^{+63}_{-74}$ & Y & 4 & $245.0$ & $250.6$ & $-5.7$ & \textbf{A} & -- & -- & $10.27^{+0.93}_{-1.25}(9.76)$ & $6.94^{+1.20}_{-1.13}(6.62)$ & U & t$^*$ \\
68 & $33.47^{+6.38}_{-8.36}$ & $2723^{+45}_{-100}$ & Y & 4 & $1091.7$ & $1077.8$ & $13.9$ & \textbf{P} & $104.09^{+7.78}_{-5.56}(101.08)$ & $108.05^{+7.34}_{-5.85}(111.27)$ & $>41.59^{+0.98}_{-1.41}(>42.10)$ & $>43.25^{+1.02}_{-1.11}(>43.11)$ & RM/SD & -- \\
69 & $115.86^{+48.24}_{-65.07}$ & $2956^{+142}_{-139}$ & Y & 4 & $297.6$ & $299.6$ & $-1.9$ & \textbf{A} & -- & -- & $4.61^{+1.22}_{-0.87}(4.30)$ & $2.61^{+0.93}_{-0.61}(2.53)$ & U & -- \\
70 & $58.47^{+12.80}_{-36.76}$ & $2789^{+101}_{-182}$ & Y & 4 & $191.9$ & $198.3$ & $-6.5$ & \textbf{A} & -- & -- & $2.23^{+0.61}_{-0.37}(2.17)$ & $2.08^{+0.66}_{-0.38}(2.08)$ & U & t$^*$ \\
71 & $23.48^{+7.88}_{-6.62}$ & $2603^{+102}_{-79}$ & Y & 4 & $235.1$ & $233.4$ & $1.7$ & \textbf{P} & $28.03^{+1.18}_{-1.01}(27.26)$ & $29.18^{+1.29}_{-1.52}(29.73)$ & $1.25^{+0.17}_{-0.14}(1.22)$ & $1.35^{+0.20}_{-0.14}(1.38)$ & RM & -- \\
72 & $17.43^{+6.65}_{-3.97}$ & $2534^{+76}_{-37}$ & Y & 4 & $72.8$ & $72.7$ & $0.1$ & \textbf{P} & $115.48^{+25.00}_{-15.45}(121.38)$ & $114.68^{+24.40}_{-14.17}(115.76)$ & $>0.81^{+0.29}_{-0.25}(>1.03)$ & $>1.39^{+0.46}_{-0.56}(>1.51)$ & RM & -- \\
73 & -- & -- & Y & 3 & $8343.1$ & $8337.2$ & $5.9$ & -- & -- & -- & -- & -- & FC & -- \\
74 & $24.33^{+13.75}_{-14.10}$ & $2617^{+138}_{-262}$ & Y & 4 & $187.9$ & $188.0$ & $-0.1$ & \textbf{A} & -- & -- & $6.32^{+0.70}_{-1.08}(6.10)$ & $3.46^{+0.80}_{-0.41}(3.30)$ & U & -- \\
75 & $9.42^{+4.35}_{-2.75}$ & $2331^{+111}_{-227}$ & N & -- & $4.0$ & $4.1$ & $-0.1$ & \textbf{F} & -- & -- & -- & -- & -- & -- \\
76 & $4.29^{+2.00}_{-1.32}$ & $1821^{+132}_{-283}$ & Y & 2 & $9.5$ & $8.6$ & $0.9$ & \textbf{P} & $45.04^{+24.80}_{-5.35}(40.68)$ & $45.89^{+24.12}_{-6.33}(42.23)$ & $1.37^{+0.40}_{-0.27}(1.50)$ & $0.64^{+0.34}_{-0.37}(0.72)$ & RM & -- \\
77 & -- & -- & Y & 2 & $34.9$ & $37.2$ & $-2.4$ & \textbf{A} & -- & -- & $0.97^{+0.13}_{-0.05}(0.96)$ & -- & U & -- \\
78 & $2.93^{+2.26}_{-1.17}$ & $1676^{+127}_{-480}$ & Y & 2 & $7.9$ & $7.6$ & $0.3$ & \textbf{P} & $31.70^{+6.97}_{-2.49}(30.96)$ & $31.52^{+6.64}_{-2.07}(31.28)$ & $1.45^{+0.41}_{-0.30}(1.59)$ & $6.36^{+2.41}_{-1.99}(7.41)$ & RM & -- \\
79 & $8.00^{+3.87}_{-3.40}$ & $2216^{+208}_{-366}$ & Y & 2 & $16.1$ & $15.1$ & $1.0$ & \textbf{P} & -- & $23.80^{+17.99}_{-1.01}(16.12)$ & -- & $1.09^{+0.14}_{-0.11}(1.00)$ & RM & -- \\
80 & $9.27^{+3.78}_{-2.70}$ & $2294^{+75}_{-131}$ & Y & 4 & $231.9$ & $241.9$ & $-10.0$ & \textbf{A} & -- & -- & $17.44^{+0.81}_{-1.10}(17.14)$ & $11.97^{+1.28}_{-0.33}(12.18)$ & CD & f \\
81 & $8.58^{+3.51}_{-2.53}$ & $2257^{+66}_{-57}$ & Y & 4 & $155.8$ & $155.6$ & $0.2$ & \textbf{P} & $38.10^{+2.81}_{-15.09}(21.30)$ & $36.63^{+3.50}_{-15.00}(19.42)$ & $2.48^{+0.47}_{-0.25}(2.26)$ & $1.30^{+0.24}_{-0.12}(1.51)$ & RM & -- \\
82 & -- & -- & N & 0 & $57.4$ & $57.2$ & $0.2$ & \textbf{F} & -- & -- & -- & -- & -- & -- \\
83 & $31.93^{+13.34}_{-14.06}$ & $2671^{+127}_{-128}$ & Y & 4 & $212.9$ & $209.0$ & $3.9$ & -- & -- & -- & -- & -- & FC & -- \\
84 & $15.07^{+5.97}_{-3.74}$ & $2490^{+81}_{-31}$ & Y & 4 & $135.0$ & $130.5$ & $4.5$ & \textbf{P} & $110.12^{+15.64}_{-10.02}(102.35)$ & $113.48^{+11.01}_{-9.39}(111.45)$ & $>3.61^{+0.70}_{-1.12}(>4.07)$ & $>3.61^{+0.37}_{-0.37}(>3.69)$ & RM & -- \\
85 & $5.65^{+3.71}_{-1.72}$ & $2099^{+118}_{-363}$ & N & -- & $-1.0$ & $-1.2$ & $0.2$ & \textbf{F} & -- & -- & -- & -- & -- & -- \\
86 & $8.51^{+6.55}_{-6.23}$ & $2352^{+85}_{-997}$ & Y & 4 & $126.6$ & $128.0$ & $-1.4$ & \textbf{A} & -- & -- & $3.36^{+0.70}_{-0.47}(3.09)$ & $3.76^{+0.38}_{-0.07}(3.70)$ & U & -- \\
87 & $13.46^{+7.95}_{-6.90}$ & $2457^{+145}_{-364}$ & Y & 2 & $6.2$ & $7.7$ & $-1.6$ & -- & -- & -- & -- & -- & FC & -- \\
88 & -- & -- & N & 0 & $8753.5$ & $8744.6$ & $8.9$ & \textbf{F} & -- & -- & -- & -- & -- & -- \\
233 & -- & -- & Y & 3 & $45.7$ & $44.3$ & $1.4$ & \textbf{P} & $65.67^{+7.12}_{-9.44}(66.80)$ & $65.28^{+8.38}_{-10.41}(66.91)$ & $>1.57^{+0.53}_{-0.54}(>1.70)$ & $2.09^{+0.24}_{-0.49}(>2.12)$ & RM & -- \\

\bottomrule
\end{tabular}

\tablecomments{
P, A, and F denote periodic, aperiodic, and flat models, respectively, with positive $\ln B$ favoring the first model in each pair. Adopted models are bold. $N_{\rm var}$ is the number of independently variable visits (out of four visits across two bands). Periods and amplitudes are posterior medians with 68\% credible intervals (best-fit values in parentheses). Amplitudes from incomplete rotations are lower limits. FC denotes potential flux calibration issues for variable objects. Classes are rotational modulation (RM), rotational modulation or smooth dipper (RM/SD), complex dipper (CD), and unknown (U). Flares (f), transits (t), transit-like events (t$^*$), and dippers are discussed in \textcolor{blue}{Ju et al. 2026}, \textcolor{blue}{Ashtari et al. 2026}, \textcolor{blue}{Kotten et al. 2026}, and \textcolor{blue}{Garza et al. 2026}, respectively. Masses and temperatures are from \textcolor{blue}{Limbach et al. 2026}, with refined values for STORM~58 in \textcolor{blue}{Vanderburg et al. 2026}.}

\end{sidewaystable*}

\begin{table}
\centering
\caption{Breakdown of Object Classification}
\label{tab:flag_combinations}
\resizebox{\columnwidth}{!}{
\begin{tabular}{lc}
\hline
\textbf{Classification} & \multicolumn{1}{c}{\textbf{Count}} \\ \hline
\textbf{Non-Variable} & \textbf{7} \\
\hspace{3mm} Flat Model Preferred & 5 \\
\hspace{3mm} No Independently Variable Visits & 2 \\
\textbf{Variable} & \textbf{29} \\
\hspace{3mm} Periodic \& Amp $<10\%$ (RM) & 11 \\
\hspace{3mm} Periodic \& Amp $\geq10\%$ (RM or SD) & 3 \\
\hspace{3mm} Aperiodic \& Amp $\geq10\%$ (CD) & 3 \\
\hspace{3mm} Aperiodic \& Amp $<10\%$ (U) & 9 \\
\hspace{3mm} Flux Calibration Issue & 3 \\ \hline
\end{tabular}
}
\tablecomments{The count of ``No Independently Variable Visits" comes from STORM 82 and 88 where the Bayes factor suggests that the light curve is variable, but each individual visit across both bands is non-variable. }
\end{table}

For the dual-band sources in our sample, we follow the procedure set out in Section \ref{sec:methods} to determine if the object is variable, determine if the variability is periodic, and estimate the period (if applicable) and amplitude. These results are summarized in Table \ref{tab: Var Results Dual}, and the cumulative quantity of each classification is shown in Table \ref{tab:flag_combinations} and discussed below. The physical parameters for select objects were calculated by \textcolor{blue}{Limbach et al. 2026}, who used all available JWST NIRCam and HST photometry for each object to compute the intrinsic photospheric luminosity, and map those luminosities onto young evolutionary tracks over the adopted ONC age range (see Section 5 in their paper for more details).

In total, there are 36 unsaturated objects observed in both the F162M and F250M bands. We find 29 of these objects to be variable and report amplitudes for 26 and periods for 14 of these objects which have sufficiently accurate flux calibration (i.e. the difference between the two visits is not a $>$10$\times$ the amplitude of either individual visit) to determine accurate periods and amplitudes. Variability is assigned on a per object basis, but in the scenario where both visits in one wavelength are variable, but both visits within the other wavelength are not, we still classify these objects as variable. However, we do not report a period or amplitude for the filter with non-variable visits. In each subsection, we explore each classification of light curves.

\subsubsection{Periodic Variability}
We find that 14 of the 29 variable objects in our sample have periodic variability. 11 of these 14 have amplitudes $<$10\% across the observing baseline, which we classify as consistent with rotationally modulated variability. The other three sources have amplitudes $\geq 10\%$, and we classify these objects as either consistent with rotationally modulated variability or a ``smooth" dipper.

Figures \ref{fig:RM1} and \ref{fig:RM2} show the light curves found to be consistent with rotationally modulated variability (periodic kernel preference and amplitude less than 10\% throughout the $\sim$65 hour baseline). The light curves are ordered in increasing rotation period length. Figure \ref{fig:RMSD} shows the light curves that could be consistent with rotationally modulated variability, but have amplitudes $\geq10\%$, placing them in the potential ``smooth dipper" category. As mentioned previously, this 10\% threshold is a bit arbitrary and is based on optical studies of stellar mass objects. There are known substellar objects with variability amplitudes $\geq 10\%$, which is why we maintain that this variability could be consistent with rotationally modulated variability, or it could be a ``smooth dipper." In these three figures, and all subsequent light curve figures, the F162M observations are shown in blue, and the F250M observations are shown in red. The unbinned and binned data is shown, as well as the median and best-fit GP results. The text box in the figure reports the median and best-fit period and amplitude. If both visits within one photometric band are not found to be variable independently, we do not report the period and amplitude for that band, but we do report the object as variable since it has a measurable variability in at least one photometric band.

In Figures \ref{fig:RM1}, \ref{fig:RM2}, and \ref{fig:RMSD}, if the best-fit period is less than the baseline of observation, we show the phase-folded light curve over that period, including the best-fit prediction over three rotations. If three rotations are not available, we extrapolate the GP to show the predicted evolution of the light curve over subsequent rotations. It is not unusual for substellar objects to show signs of evolution as quickly as rotation to rotation \citep[e.g. SIMPJ0136+0933][]{Artigau2009,Croll,McCarthy2024}, so slight changes to the structure of the light curve between rotations is not an automatic dismissal of measurement of a rotation period. If the best-fit period is longer than the baseline of observations, we show the distribution of rotation periods, and mark the median and best-fit period for each band with a dashed and solid line, respectively. In the posterior plots, the observational baseline is marked with a dotted gray line.

For sources classified as periodic, we report median periods from $28.03^{+1.18}_{-1.01}$ h (STORM 71) to $380.25^{+188.90}_{-118.79}$ h (STORM 61)  in the F162M band and from $23.80^{+17.99}_{-1.01}$ h (STORM 79) to $379.34^{+186.61}_{-117.12}$ h (STORM 61)  in the F250M band, with median variability amplitudes ranging from $>0.78^{+0.12}_{-0.12}$\% (STORM 61) to $>41.59^{+0.98}_{-1.41}$\% (STORM 68) in the F162M band and from $0.64^{+0.34}_{-0.37}$\% (STORM 76) to $>43.25^{+1.02}_{-1.11}$\% (STORM 68) in the F250M band. We note that for objects with rotation periods longer than the baseline of observation, the reported amplitude is a minimum amplitude, since we do not predict the behavior of the light curve beyond the baseline of observation. We also would like to note that the reported periods have large errors. This is due to a combination of factors including the observation strategy and the total baseline of observation compared to the rotation period of the object. For our longest period, STORM 61, the error is nearly 50\% of the median period, showing that the distribution of potential periods is quite large for this source. This is just one example, and without an uninterrupted, longer baseline, we cannot improve upon these period measurements, and for those objects with best-fit periods longer than the baseline of observation, or those with poor phase-coverage, we suggest that the reported values be considered candidate periods.

\begin{figure*}
    \centering
    \includegraphics[width=0.9\linewidth]{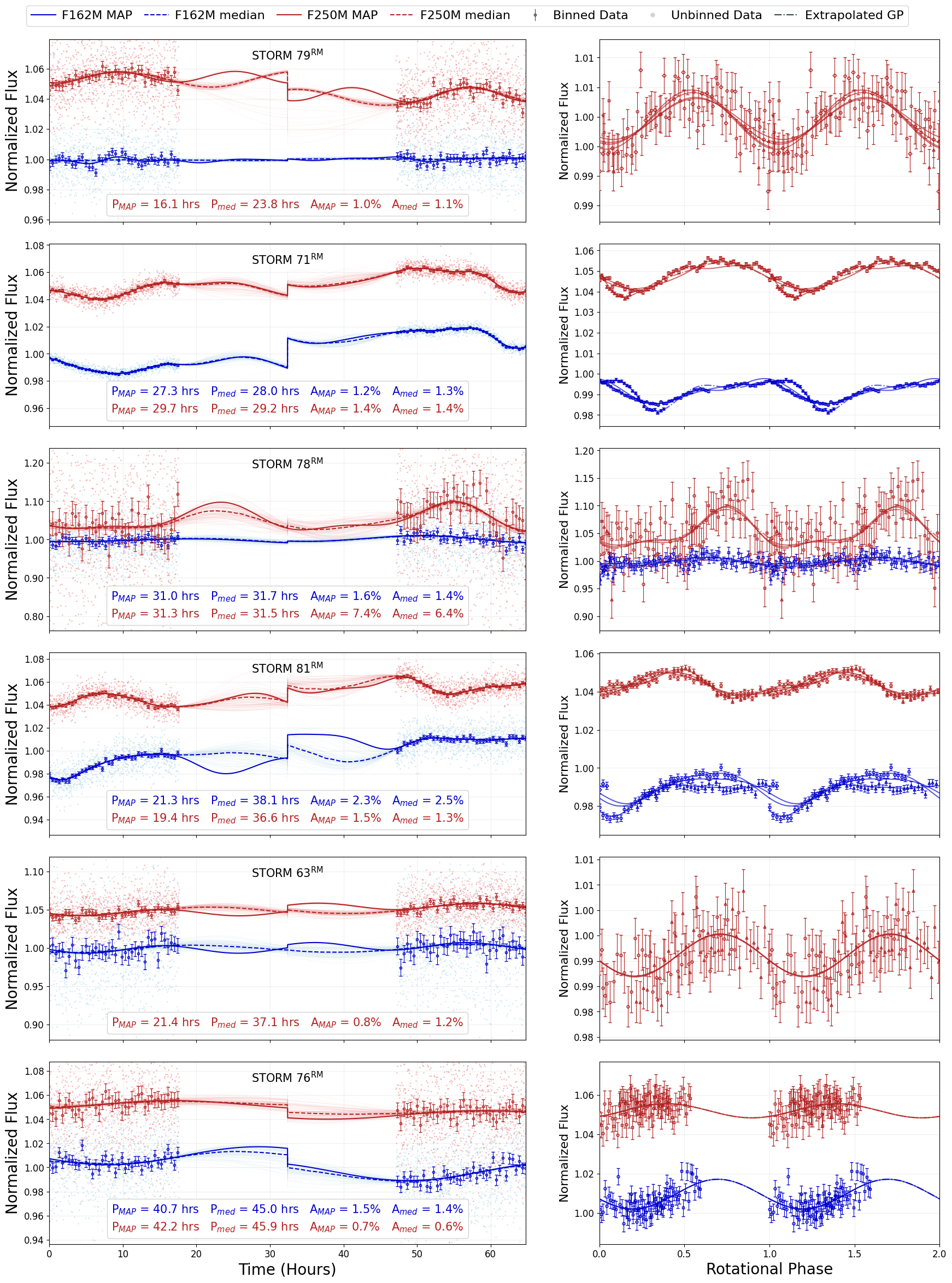}
    \caption{\textbf{Left:} Light curves for variable objects that have been identified as being consistent with rotationally modulated variability (having periodic variability and have best-fit amplitudes $<$10\%). The left column shows the unbinned data, binned, data, best-fit GP, and median fit GP for both the F162M (blue) and F250M (red) band. \textbf{Right:} Phase folded light curve on the best-fit period.}
    \label{fig:RM1}
\end{figure*}

\begin{figure*}
    \centering
    \includegraphics[width=\linewidth]{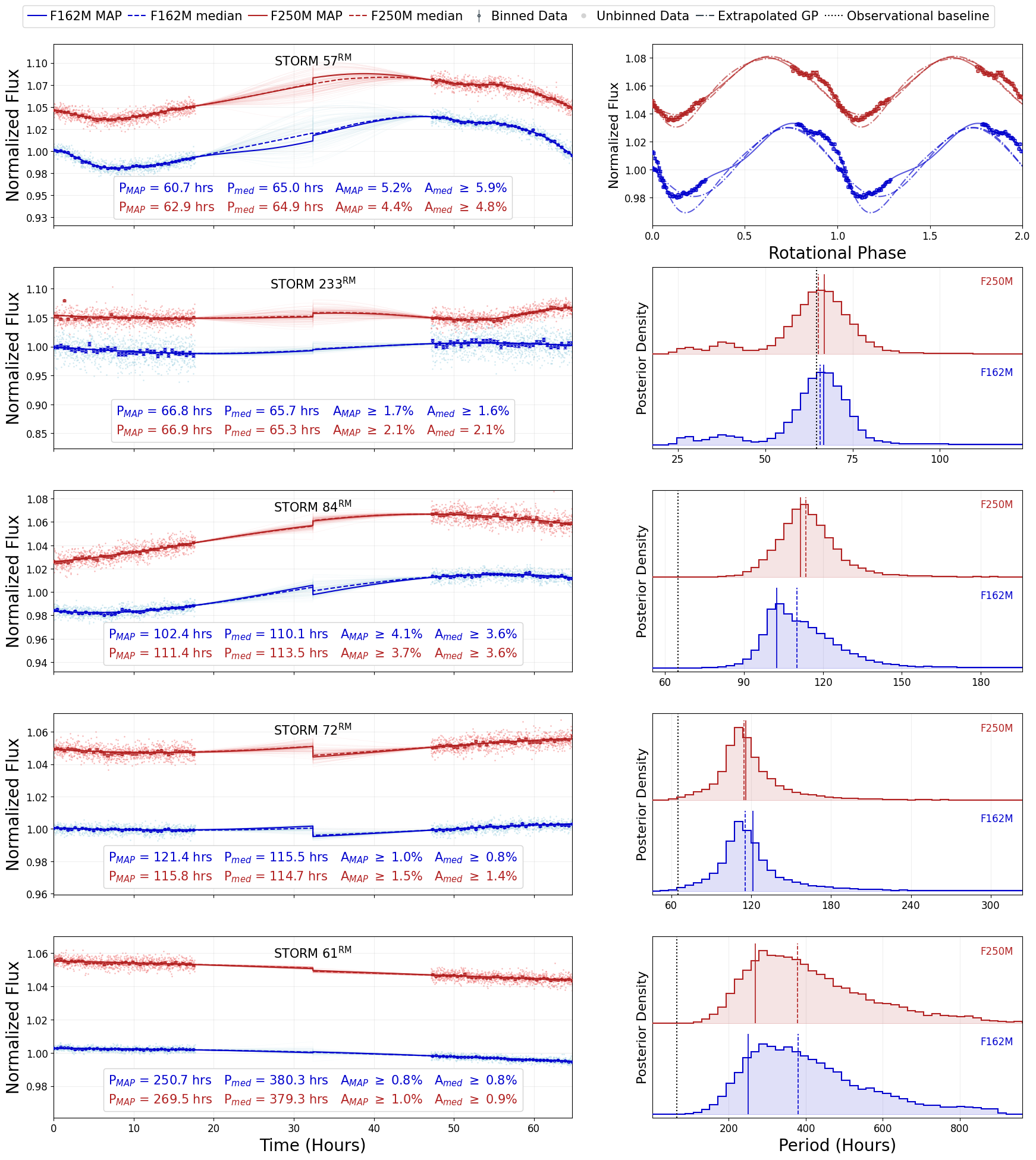}
    \caption{\textbf{Continued: Left:} Light curves for variable objects that have been identified as being consistent with rotationally modulated variability (having periodic variability and have best-fit amplitudes $<$10\%). The figure column shows the unbinned data, binned, data, best-fit GP, and median fit GP for both the F162M (blue) and F250M (red) band. The text in the box gives the best-fit and median amplitude, and the superscripts give the variability class and notes from Table \ref{tab: Var Results Dual} \textbf{Right:} Phase folded light curve on the best-fit period. If the period is longer than the baseline of observation, the distribution of periods from 100 samples of the GP fit are shown. The best-fit (solid) and median (dashed) period are marked and the dotted gray line shows the baseline of observation.}
    \label{fig:RM2}
\end{figure*}

\begin{figure*}
    \centering
    \includegraphics[width=\linewidth]{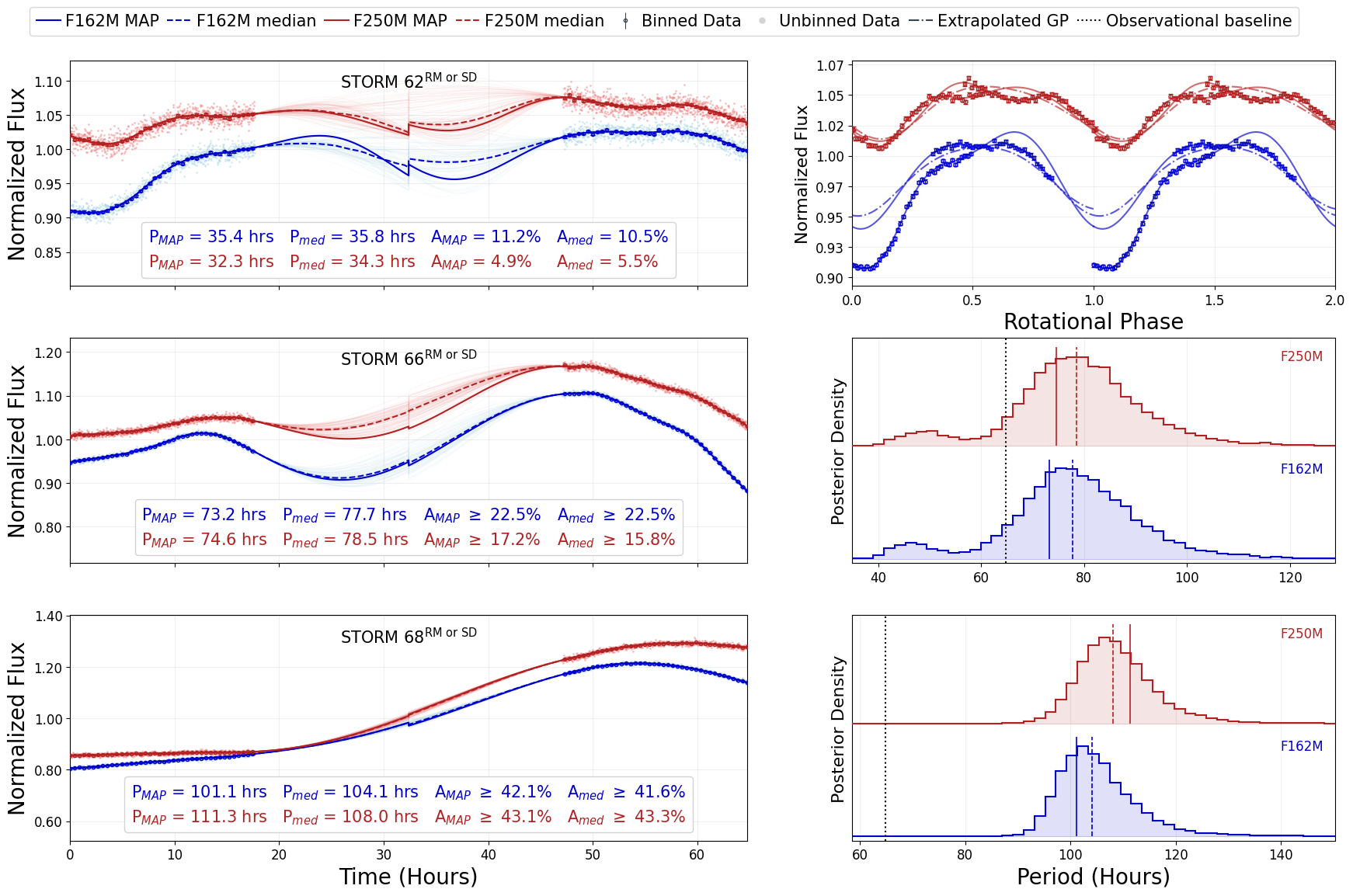}
    \caption{\textbf{Left:} Light curves for variable objects that have been identified as consistent with rotationally modulated variability or being a ``smooth'' dipper (having periodic variability and have amplitudes $\geq$10\%).The left column shows the unbinned data, binned, data, best-fit GP, and median fit GP for both the F162M (blue) and F250M (red) band. The text in the box gives the best-fit and median amplitude, and the superscripts give the variability class and notes from Table \ref{tab: Var Results Dual} \textbf{Right:} Phase folded light curve on the best-fit period. If the period is longer than the baseline of observation, the distribution of periods from 100 samples of the GP fit are shown. The best-fit (solid) and median (dashed) period are marked and the dotted gray line shows the baseline of observation.}
    \label{fig:RMSD}
\end{figure*}

\subsubsection{Aperiodic Sources}
We find that 12 of the 29 variable objects in our sample have aperiodic variability. Nine of these 12 have amplitudes $<$10\% across the observing baseline, which we classify as ``unknown" mechanism of variability. It is possible that the observed variability is due to a low amplitude portion of ``dipper"-like behavior, and that our baseline is too short to capture the high-amplitude fluctuations. All objects classified as potential ``dippers" (smooth or complex) are explored in the accompanying paper \textcolor{blue}{Garza et al. 2026}. The other three sources have amplitudes $\geq 10\%$, and we classify these objects as a ``complex" dipper.

\begin{figure*}
    \centering
    \includegraphics[width=\linewidth]{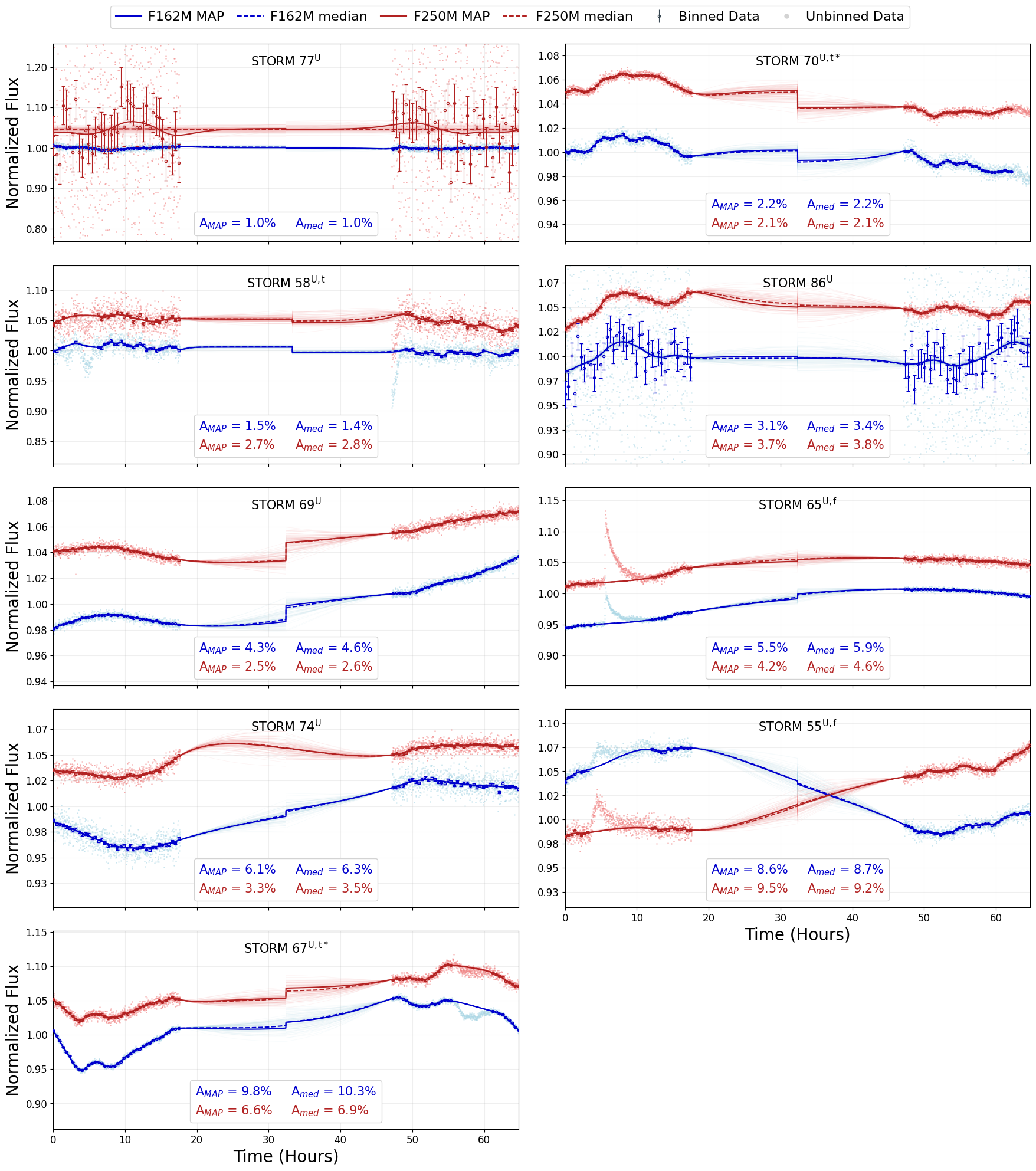}
    \caption{The light curves for variable objects that have been identified as having aperiodic variability and have best-fit amplitudes $<$10\% (which we classify as an ``unknown'' mechanism of variability). The unbinned data, binned data, best-fit GP, and median fit GP are shown for both the F162M (blue) and F250M (red) band. The text in the box gives the best-fit and median amplitude, and the superscripts give the variability class and notes from Table \ref{tab: Var Results Dual}.}
    \label{fig:unknown}
\end{figure*}

\begin{figure*}
    \centering
    \includegraphics[width=\linewidth]{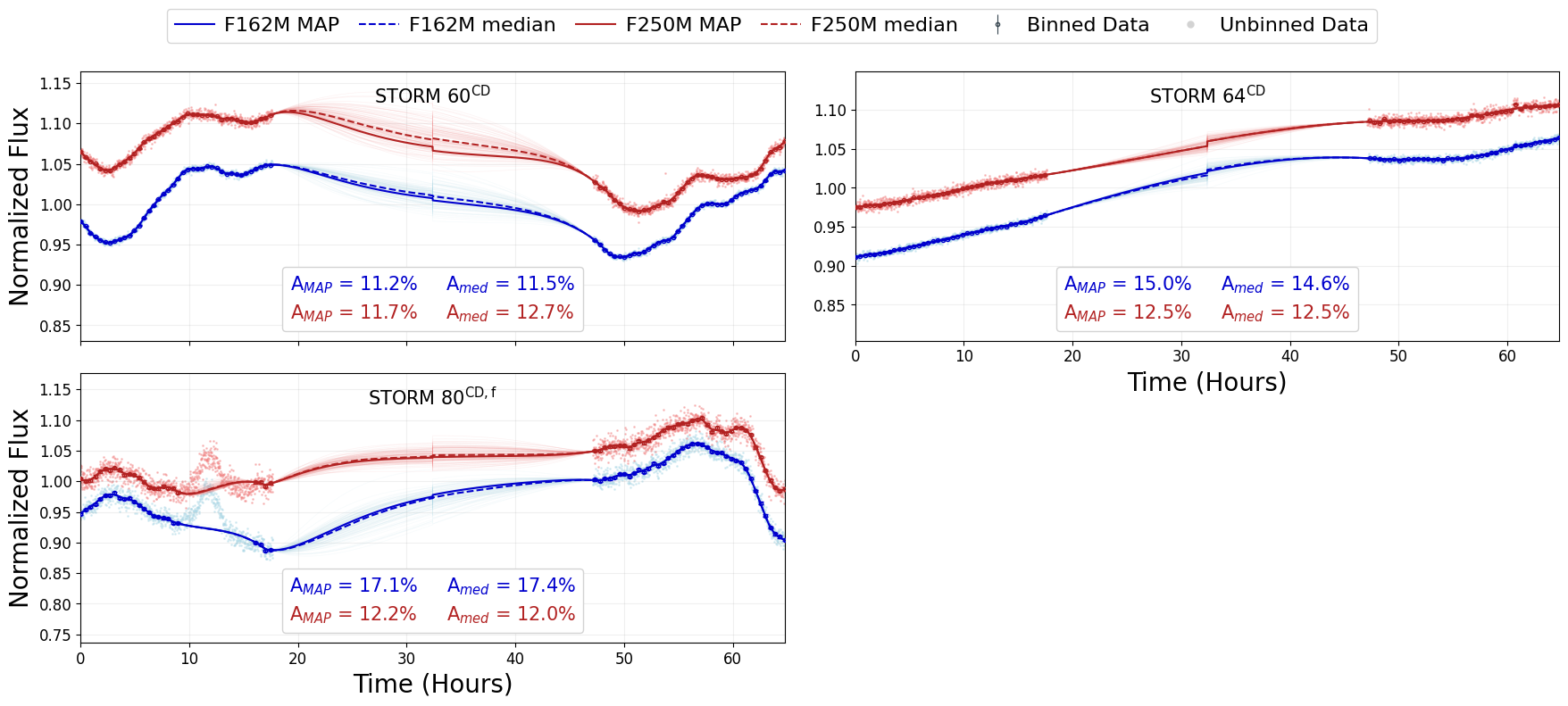}
    \caption{Same as Figure \ref{fig:unknown}, but for variable objects that have been classified as aperiodic variables, and that have best-fit amplitudes $\geq$10\% (which we classify as ``complex'' dippers).}
    \label{fig:CD}
\end{figure*}

Figure \ref{fig:unknown} and \ref{fig:CD} show the light curves for the aperiodic variable objects, shown in order of increasing amplitude. For some sources (STORM 64 (CD), STORM 65 (U) STORM 69 (U), STORM 74 (U), STORM 77 (U), and STORM 86 (U)), the aperiodic kernel was marginally preferred over the periodic kernel. We ultimately agreed with the Bayes Factor on each of these light curves because there were rapid changes in flux, sharp points, or other derivative discontinuities in the light curve that are not expected for rotationally modulated variability. In order to determine whether we agree with the Bayes Factor assessment, we phase folded data on the best-fit period to determine if the periodic kernel produced a good fit for the light curve. These light curves and their phase-folded companions are shown in Figure \ref{fig:ma} in Appendix \ref{sec:appendix}.

\subsubsection{Sources with Flux Calibration Errors}

\begin{figure*}
    \centering
    \includegraphics[width=\linewidth]{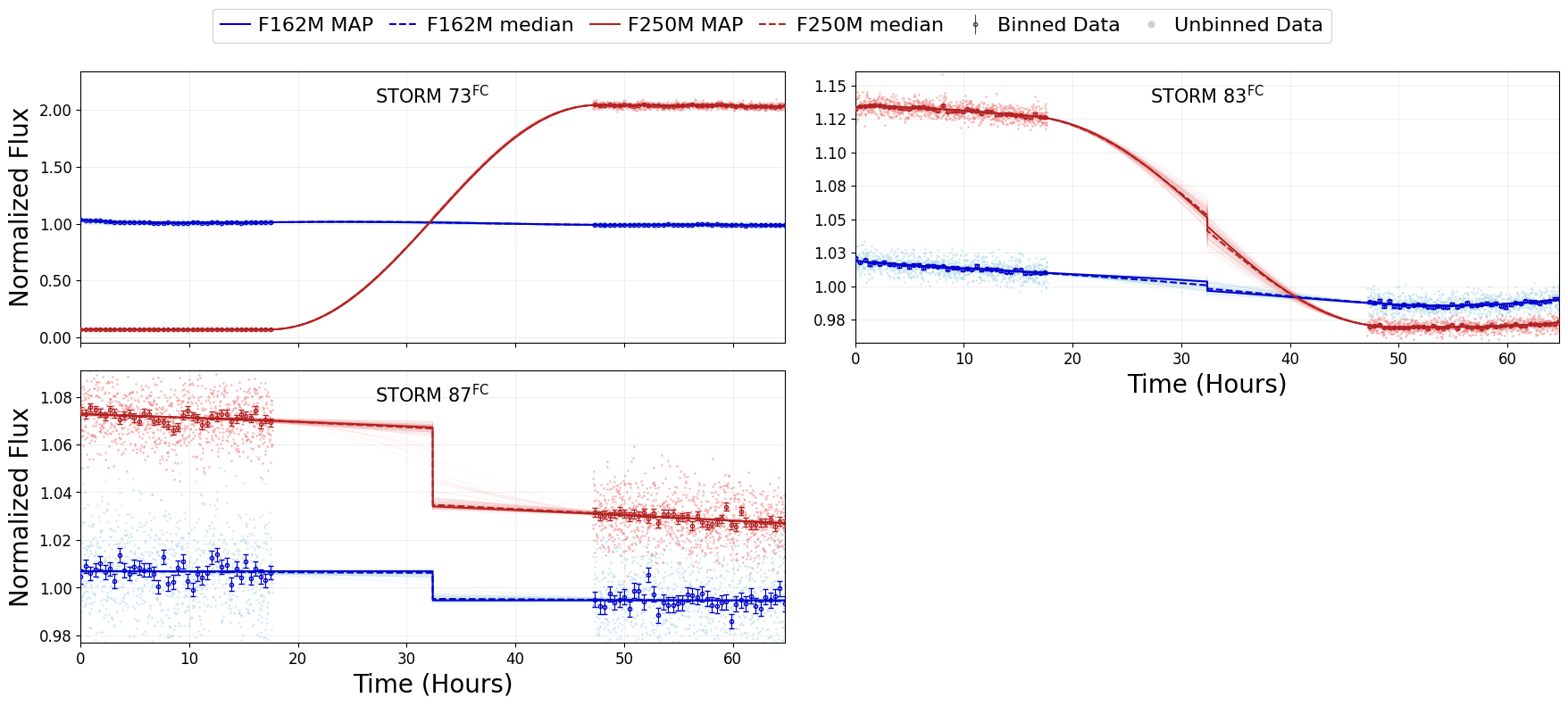}
    \caption{Same as Figure  \ref{fig:unknown}, but for variable objects that are flagged because of flux calibration errors/issues. We do not report periods or amplitudes for these objects.}
    \label{fig:FC}
\end{figure*}

There are three sources in our dual-band sample that pass both criteria for being marked variable: one or both variable GPs are preferred over the flat-line model, and at least one visit independently has a measurable variability. However, unlike the aforementioned sources, these objects are flagged for flux calibration errors becuase the difference in flux between the two visits being 10 times larger than the amplitude of either visit in the same photometric band. These light curves are shown in Figure \ref{fig:FC}.

\subsubsection{Sources with No Variability Detected}

\begin{figure*}
    \centering
    \includegraphics[width=\linewidth]{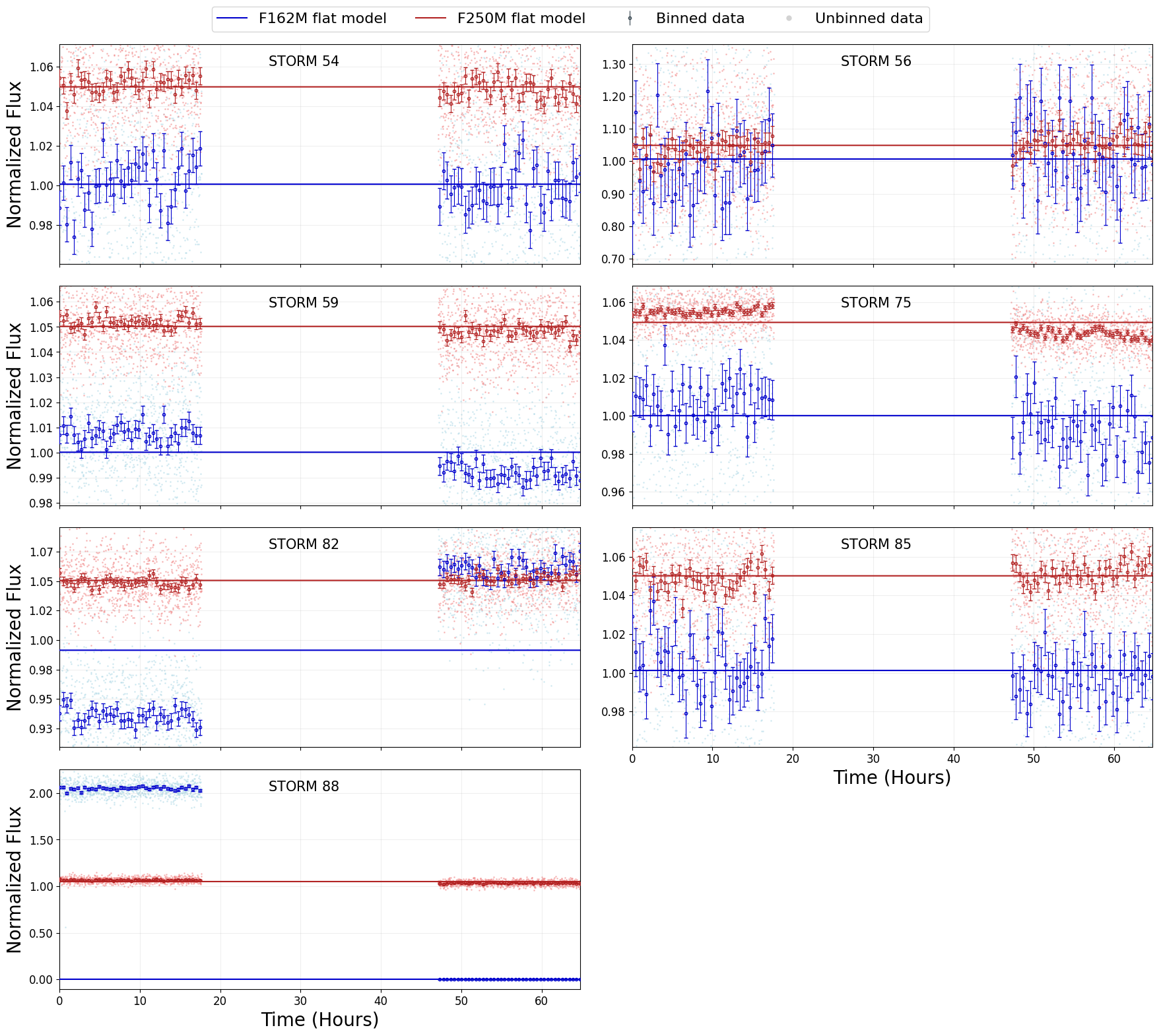}
    \caption{Same as Figure \ref{fig:unknown}, but for objects where we do not detect any variability. The solid lines here show the flat line model for both the F162M (blue) and F250M (red) band.}
    \label{fig:flatlcs}
\end{figure*}

There are seven sources in our dual-band sample where we do not detect variability, shown in Figure \ref{fig:flatlcs}). A flat-line fit is preferred over either variable GP for five sources, and an additional two (STORM 82 and STORM 88) are preferred by the variable kernels over a flat line, but each visit in each band independently does not exhibit any variability, so we also classify these sources as having no detected variability. We also note that these seven objects not classified as variable may not be true sources (e.g. dust clumps). So, the positive variability detection of 29/36 light curves, which equates to 81\% of our sample, is only a lower limit on the fraction of variable sources.

\subsubsection{Period vs. Mass Relation}

\citet{Scholz2018MassPeriod} report a correlation between rotation period and mass in the substellar regime using a sample of brown dwarfs (with masses $\gtrsim 0.02M_{{\odot}}$) from the molecular cloud of Taurus, which has an age of $\sim 2$ Myr. The premise of this relation comes from the idea that at their formation, more massive substellar objects should have larger radii, and thus longer rotation periods than their less massive counterparts. As substellar objects age, cool, and contract, they approach a common radii of $\sim 1 \mathrm{R_{Jup}}$ \citep{Burrows2001} by about $\sim 300$ Myr. Their contraction leads to a ``spin-up" effect, where, on average, older substellar objects have shorter rotation periods \citep{Vos2022}. This is not to say that all old substellar objects have incredibly fast rotations, but that any individual object will ``spin-up", that is, have a decreasing rotation period, as it ages. Rotation periods are unique from object to object, due to the initial conditions and initial angular momentum of the disk, so any individual young object could be rotating faster than any individual older object, but when evaluated as a large sample, a trend of older objects rotating faster begins to emerge \citep[Figure 12 in][]{Vos2022}. By analyzing the mass-period relation in a young coeval sample of predominantly substellar objects, we can observe these objects at their birth and better inform substellar evolution models. Since all objects presented in this work are in the same cluster, it is reasonable to assume that they are approximately the same age. Although there may be a slight age dispersion across the sample, it is relatively small, and a cluster still represents an unparalleled opportunity for a coeval sample. 

\begin{figure*}
    \centering
    \includegraphics[width=0.9\linewidth]{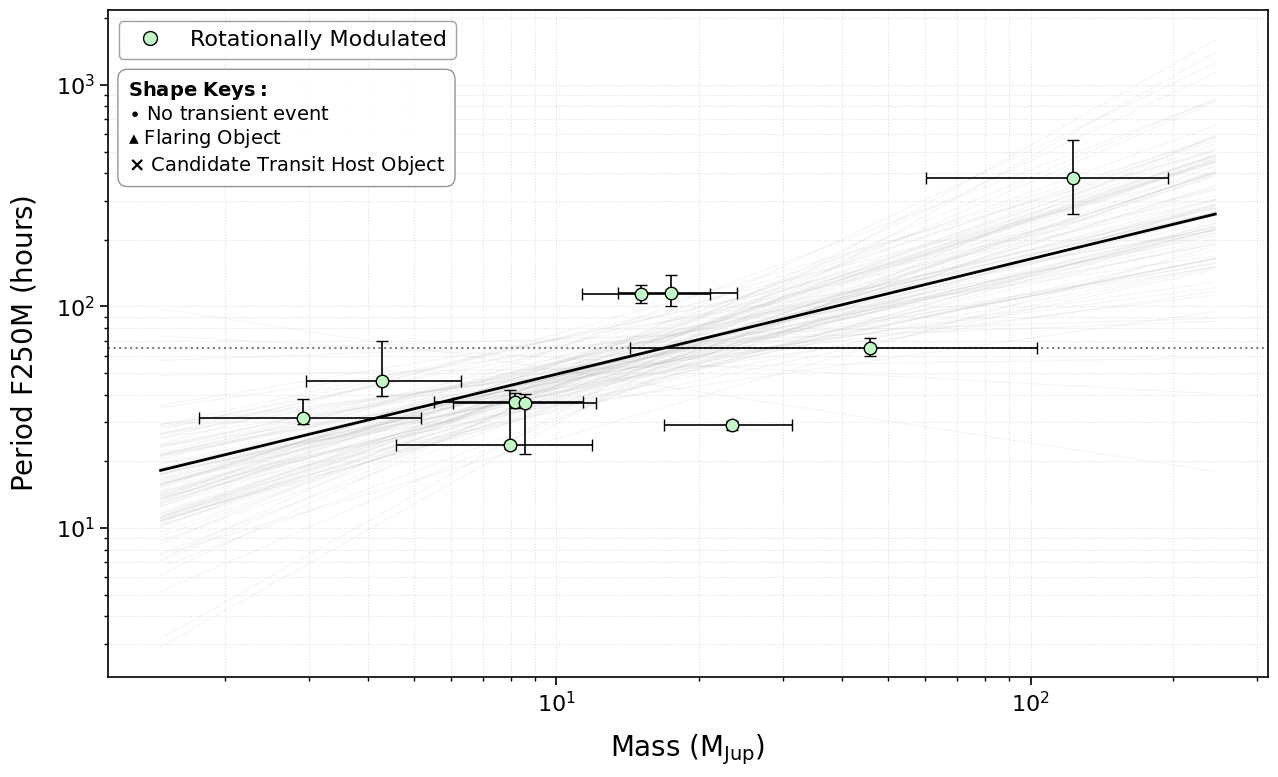}
    \caption{Mass-period relation for the 10 objects which we have estimated masses for and have identified as having variability consistent with rotationally modulated variability from our dual-band sample. The dotted gray line shows the baseline of observation. The solid line shows the median linear relation between the median F250M period and object mass, inferred with an MCMC fit. Grey lines show 100 random draws from the posterior distribution. The fit indicates a positive trend, with longer F250M periods occurring predominantly at higher masses.}
    \label{fig:massrot}
\end{figure*}

For the 10 objects that we identify as having variability consistent with rotationally modulated variability from our dual-band sample and have a measured mass for, we investigated the relationship between mass and period (Figure \ref{fig:massrot}). The masses were calculated in \textcolor{blue}{Limbach et al. 2026}, using evolutionary model retrievals. We perform a linear MCMC fit in log-space with an additional parameter to account for intrinsic scatter due to the diversity of substellar objects. We ran 80,000 steps with a 10,000-step burn-in, which ensures convergence.

The MCMC analysis reveals a tentative trend between period and mass with a median slope of $0.52^{+0.23}_{-0.20}$ (a 2.6$\sigma$ deviation from a flat line) in log-log space. We also evaluate the Pearson correlation coefficient and find $r =0.65^{+0.11}_{-0.13}$. 

Since our baseline of observation is less than the measured period for four of our objects, we performed an injection and recovery test to determine if we could indeed recover periods longer than our observational baseline. For synthetic light curves with a comparable signal-to-noise ratio, phase, approximate period, and amplitude of the light curves with periods longer than the observation baseline, we are able to recover the period. This includes our longest period of $\sim$380 hours (STORM 61). Of course, since the baseline of observation is much shorter than the rotation period of these objects, the recovered period also has large errors, similar to the measurements from our data. Furthermore, we perform a leave-one-out analysis on this subsample. The median slope remains positive for all ten iterations and is greater than one standard deviation away from a flat-line in all cases. STORM 61 ($\sim$ 380 h) and STORM 71 ($\sim$ 29 h) have the greatest impact on the slope, but the positive correlation between mass and period is not driven exclusively by either source. Although the light-curve morphologies of these ten objects are consistent with rotational modulation, none exhibits a strong Bayesian preference for the periodic kernel over the aperiodic kernel. The inferred relation is dependent on these periodic timescales being the true rotation period of each object.

We recover the same qualitative positive correlation reported by \citet{Scholz2018MassPeriod} who report on another higher-mass and slightly older ($\sim$2\,Myr) sample of young substellar objects in Taurus. This work extends the mass-period relation into the planetary-mass regime, nearly an order of magnitude less than the objects observed in \citet{Scholz2018MassPeriod}. However, the rotation periods of the objects presented in this work are $\approx$2 times as long as the periods presented in \citet{Scholz2018MassPeriod} for objects of similar masses. For example, our trend line suggests a period of $\sim$70-80 hours for a mass of 20M$_{Jup}$, but in \citet{Scholz2018MassPeriod}, the same mass is predicted to have a period of $\sim$25-30 hours. Similarly, for a 100M$_{Jup}$ source, the trend line predicts a period of nearly 200 hours, whereas \citet{Scholz2018MassPeriod} predicts a period of $\sim$90-100 hours. Since the ONC sources are expected to be about $\sim$1\,Myr younger than the sources in Taurus, this difference in rotation period for the same mass may imply that there is an age dependence on the period-mass relation. It is known that as substellar objects age they ``spin up" \citep[e.g.][]{Burrows2001,Vos2022}, so it makes sense that a younger population of objects would have longer rotation periods since they have had less time to spin up. 
The evolution of rotation period distributions and the period-mass relation with age has been explored for both low-mass stars and brown dwarfs \citep[e.g.][]{Scholz2005,Lamm2005,Irwin2008,2019ApJ...872..159M}. However, whether this age dependence extends into the planetary-mass regime remains large unexplored. Differences in observational techniques (e.g. ground- vs space-based telescopes), calculation of source mass and periods, and uncertainties in the ages of the two clusters complicate the comparisons between populations. With additional surveys like the one presented in this work spanning a range of ages, the period-mass relation may provide an independent method for constraining the relative ages of young substellar (including planetary-mass) populations.
The period vs. mass relation from this work, the MCMC fit, and 100 samples from the MCMC are shown in Figure \ref{fig:massrot}. The errors on the mass and period estimates are quite large, and longer observations (to more precisely measure the rotation period) and spectra (to more precisely constrain the mass) would allow for a tighter constraint on the trend.

\subsection{Variability Results for Targets of Interest}\label{sec:Ooi}

The objects listed in the following sections are objects of interest for other studies within {\it The First JWST Monitoring of the Orion Nebula Cluster} paper series, and the summary of their parameters is shown in Table \ref{tab: Var Results Single}. Understanding the underlying variability is crucial to the proper interpretation of transient events (e.g. whether transit and flare fits are reliable). This section includes objects of interest from the dual-band sample presented above, as well as select objects only observed with the F250M filter. Furthermore, knowing the rotation period of these objects can be helpful for classification of the object itself and combined with future \textit{$v \sin (i)$} measurements, can allow us to estimate the inclination of the host, which can further our understanding of secondary companion systems.

\begin{sidewaystable*}
\centering
\caption{Variability Results for Objects of Interest}
\label{tab: Var Results Single}
\scriptsize
\setlength{\tabcolsep}{2.0pt}
\renewcommand{\arraystretch}{1.25}
\begin{tabular}{lcccccccccccccc}
\toprule
STORM & Mass & $T_{\rm eff}$ & Var. & $N_{\rm var}$ & $\ln B_{P/F}$ & $\ln B_{A/F}$ & $\ln B_{P/A}$ & Model & $P_{162}$ & $P_{250}$ & $A_{162}$ & $A_{250}$ & Class & Notes \\
 & ($M_{\rm Jup}$) & (K) &  &  &  &  &  &  & (hr) & (hr) & (\%) & (\%) &  & \\
\midrule
\multicolumn{15}{c}{Candidate Transit Hosts} \\
\midrule
58 & $6.77^{+2.76}_{-2.64}$ & $2035^{+283}_{-53}$ & Y & 4 & 25.6 & 35.1 & -9.5 & \textbf{A} & -- & -- & $1.43^{+0.22}_{-0.09}\;(1.46)$ & $2.84^{+0.30}_{-0.19}\;(2.74)$ & U & t \\
67 & $24.98^{+6.24}_{-6.32}$ & $2641^{+63}_{-74}$ & Y & 4 & 245.0 & 250.6 & -5.7 & \textbf{A} & -- & -- & $10.27^{+0.93}_{-1.25}\;(9.76)$ & $6.94^{+1.20}_{-1.13}\;(6.62)$ & U & t$^{*}$ \\
70 & $58.47^{+12.80}_{-36.76}$ & $2789^{+101}_{-182}$ & Y & 4 & 191.9 & 198.3 & -6.5 & \textbf{A} & -- & -- & $2.23^{+0.61}_{-0.37}\;(2.17)$ & $2.08^{+0.66}_{-0.38}\;(2.08)$ & U & t$^{*}$ \\
123 & $83.60^{+23.60}_{-49.00}$ & $2837^{+135}_{-106}$ & Y & 2 & 162.8 & 164.5 & -1.7 & \textbf{A} & -- & -- & -- & $12.65^{+1.20}_{-0.87}\;(12.96)$ & CD & t$^{*}$ \\
199 & $12.40^{+4.40}_{-3.40}$ & $2434^{+41}_{-60}$ & Y & 2 & 171.6 & 172.7 & -1.1 & \textbf{P}$^{*}$ & -- & $53.71^{+7.45}_{-5.25}\;(53.34)$ & -- & $13.34^{+1.03}_{-1.09}\;(13.11)$ & RM/SD & t$^{*}$ \\
201 & $25.60^{+10.70}_{-10.50}$ & $2631^{+111}_{-106}$ & Y & 2 & 92.4 & 95.8 & -3.4 & \textbf{A} & -- & -- & -- & $19.77^{+1.05}_{-1.14}\;(19.59)$ & CD & t$^{*}$ \\
241 & $76.70^{+11.60}_{-48.30}$ & $2834^{+95}_{-156}$ & Y & 2 & 78.2 & 80.0 & -1.8 & \textbf{P}$^{*}$ & -- & $44.26^{+16.87}_{-18.68}\;(24.54)$ & -- & $2.00^{+1.20}_{-0.30}\;(1.92)$ & RM & t$^{*}$ \\
243 & $46.00^{+11.70}_{-15.30}$ & $2752^{+92}_{-50}$ & Y & 2 & 76.0 & 70.6 & 5.4 & \textbf{P} & -- & $48.91^{+0.77}_{-0.64}\;(48.87)$ & -- & $3.03^{+0.16}_{-0.16}\;(3.07)$ & RM & t$^{*}$ \\
244 & $51.00^{+18.10}_{-35.10}$ & $2774^{+109}_{-267}$ & Y & 2 & 120.0 & 123.3 & -3.3 & \textbf{A} & -- & -- & -- & $7.42^{+1.06}_{-1.20}\;(7.34)$ & U & t$^{*}$ \\
253 & $13.40^{+5.00}_{-3.60}$ & $2452^{+60}_{-41}$ & Y & 2 & 70.4 & 75.8 & -5.4 & \textbf{A} & -- & -- & -- & $14.06^{+1.39}_{-1.38}\;(13.79)$ & CD & f, t$^{*}$ \\
264 & $19.70^{+7.00}_{-8.20}$ & $2556^{+104}_{-75}$ & Y & 2 & 139.4 & 142.3 & -2.9 & \textbf{A} & -- & -- & -- & $10.08^{+1.24}_{-1.14}\;(10.11)$ & CD & t$^{*}$ \\
\midrule
\multicolumn{15}{c}{Flares} \\
\midrule
55 & $20.24^{+40.48}_{-6.60}$ & $2585^{+270}_{-123}$ & Y & 4 & 229.4 & 237.0 & -7.6 & \textbf{A} & -- & -- & $8.69^{+1.17}_{-1.25}\;(8.59)$ & $9.22^{+1.05}_{-1.28}\;(9.48)$ & U & f \\
65 & $49.20^{+13.40}_{-25.70}$ & $2753^{+113}_{-128}$ & Y & 4 & 227.3 & 231.2 & -3.9 & \textbf{A} & -- & -- & $5.88^{+0.62}_{-1.08}\;(5.45)$ & $4.56^{+0.75}_{-0.73}\;(4.24)$ & U & f \\
80 & $9.27^{+3.78}_{-2.70}$ & $2294^{+75}_{-131}$ & Y & 4 & 231.9 & 241.9 & -10.0 & \textbf{A} & -- & -- & $17.44^{+0.81}_{-1.10}\;(17.14)$ & $11.97^{+1.28}_{-0.33}\;(12.18)$ & CD & f \\
121 & $81.50^{+18.00}_{-53.30}$ & $2837^{+113}_{-161}$ & Y & 2 & 150.9 & 153.9 & -2.9 & \textbf{A} & -- & -- & -- & $9.19^{+1.16}_{-0.80}\;(9.51)$ & U & f \\
194 & $17.60^{+33.80}_{-7.00}$ & $2495^{+324}_{-53}$ & Y & 2 & 595.3 & 597.5 & -2.2 & \textbf{A} & -- & -- & -- & $43.51^{+1.21}_{-1.06}\;(43.70)$ & CD & f \\
196 & $35.30^{+100.50}_{-9.60}$ & $2736^{+275}_{-104}$ & Y & 2 & 105.3 & 113.6 & -8.3 & \textbf{A} & -- & -- & -- & $7.36^{+0.04}_{-0.05}\;(7.37)$ & U & f \\
197 & $39.60^{+24.10}_{-23.40}$ & $2755^{+111}_{-242}$ & Y & 2 & 101.2 & 103.6 & -2.3 & \textbf{P}$^{*}$ & -- & $53.58^{+13.50}_{-22.80}\;(30.34)$ & -- & $4.83^{+2.37}_{-1.34}\;(3.40)$ & RM & f \\
246 & $21.20^{+8.30}_{-10.70}$ & $2599^{+89}_{-229}$ & Y & 2 & 61.8 & 60.9 & 0.9 & \textbf{P} & -- & $77.87^{+48.81}_{-7.37}\;(73.42)$ & -- & $>2.73^{+0.39}_{-0.39}\;(>3.10)$ & RM & f \\
249 & $18.90^{+29.70}_{-8.40}$ & $2524^{+284}_{-89}$ & Y & 2 & 108.9 & 104.2 & 4.8 & \textbf{P} & -- & $46.54^{+1.28}_{-1.11}\;(46.40)$ & -- & $3.79^{+0.22}_{-0.15}\;(3.77)$ & RM & f \\
253 & $13.40^{+5.00}_{-3.60}$ & $2452^{+60}_{-41}$ & Y & 2 & 70.4 & 75.8 & -5.4 & \textbf{A} & -- & -- & -- & $14.06^{+1.39}_{-1.38}\;(13.79)$ & CD & f, t$^{*}$ \\
265 & $17.50^{+6.70}_{-4.10}$ & $2536^{+77}_{-79}$ & Y & 2 & 66.2 & 67.8 & -1.6 & \textbf{P}$^{*}$ & -- & $26.97^{+14.04}_{-1.39}\;(26.70)$ & -- & $1.73^{+0.06}_{-0.07}\;(1.67)$ & RM & f \\
\bottomrule
\end{tabular}
\tablecomments{
P, A, and F denote periodic, aperiodic, and flat models, respectively, 
with positive $\ln B$ favoring the first model in each pair. 
Adopted models are bold, and asterisks in the Model column indicate 
adopted GP kernels that differ from the evidence-preferred kernel. 
$N_{\rm var}$ is the number of independently variable visits, 
with a maximum of four for dual-band sources and two for single-band sources. 
Periods and amplitudes are reported as posterior medians with 68\% 
credible intervals, with MAP values in parentheses. 
Amplitudes from incomplete rotations are reported as lower limits. 
Classes are rotational modulation (RM), rotational modulation or 
smooth dipper (RM/SD), complex dipper (CD), and unknown (U). 
Amplitude-based classifications are determined using the MAP 
peak-to-peak amplitude, with high-amplitude variability defined as 
an amplitude $\geq 10\%$ in either photometric band for dual-band 
sources or in F250M for single-band sources. 
FC denotes sources with potential flux calibration issues. 
The Notes column identifies flares (f), transits (t), and masked 
transit or transit-like events (t$^{*}$). 
Flares are identified in \textcolor{blue}{Ju et al. 2026}, 
transits are identified in \textcolor{blue}{Ashtari et al. 2026}, 
and transit-like events are flagged in \textcolor{blue}{Kotten et al. 2026}. 
Dippers are explored in \textcolor{blue}{Garza et al. 2026}. 
Sources exhibiting both flares and transits are included in both sections. 
Masses and effective temperatures are from 
\textcolor{blue}{Limbach et al. 2026}, with refined values for 
STORM 58 from \textcolor{blue}{Vanderburg et al. 2026}.
}
\end{sidewaystable*}

\subsubsection{Targets with candidate transit-like events} \label{sec:transits}
Evidence for transiting secondary companions is presented in accompanying papers (STORM 58: \textcolor{blue}{Ashtari et al. 2026} and other transit-like events are flagged in \textcolor{blue}{Kotten et al. 2026}). In this work, we present an analysis of the underlying variability to determine if the host is variable, and if that variability is periodic and can be attributed to rotationally modulated variability or is aperiodic. In all cases, the transits or transit-like events were masked prior to variability analysis. We masked the entirety of the transit, using the transit midpoint and a conservative transit duration (transit duration including the upper $1\sigma$ uncertainty) presented in \textcolor{blue}{Kotten et al. 2026}. In the case of STORM 253, which also has flares (see Section \ref{sec:flares} and \textcolor{blue}{Ju et al. 2026}), the flares were also masked prior to variability analysis.

\begin{figure*}
    \centering
    \includegraphics[width=0.88\linewidth]{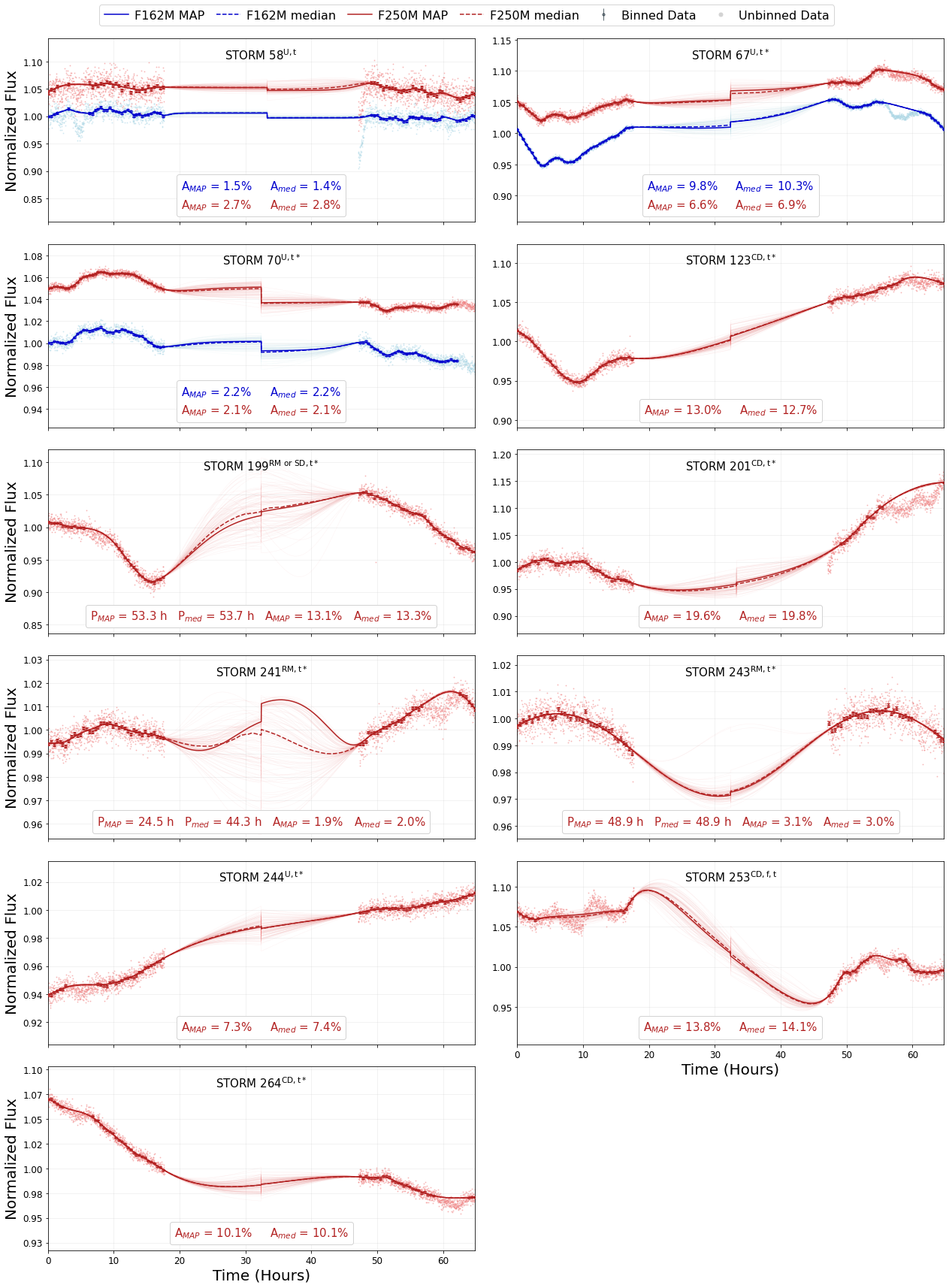}
    \caption{Light curves of all survey objects identified as candidate secondary companion hosts by \textcolor{blue}{Ashtari et al. 2026} (STORM 58) and other transit-like features identified in the STORM light curves by\textcolor{blue}{Kotten et al. 2026}. The solid blue line is the best-fit for the F162M band, and solid red line is the best-fit for the F250M band. The dashed blue and red lines are the median fit for the F162M and F250M band, respectively. The discontinuity halfway through the light curve at $\sim$32.5 h addresses the flux offset measured. The measured amplitude corrects for the measured flux offset.}
    \label{fig:TransitingLcs}
\end{figure*}

The light curves for all hosts with transiting secondary companions (or transit-like events) are shown in Figure \ref{fig:TransitingLcs}. Three of the eleven objects -- STORM 58, STORM 67, and STORM 70 -- were observed in both the F162M and F250M bands, and their light curves and fits are shown in blue and red, respectively, with the F250M light curve offset by 0.05. All objects in this subsample of candidate transit secondary companion hosts (STORM~58) and other STORM objects with transit-like features identified by \textcolor{blue}{Kotten et al. 2026} are classified as variable and do not have flux calibration issues. A more comprehensive analysis of the variability of STORM 58 can be found in Subsection \ref{sec:storm58}. 

The light curves of these STORM objects show a diverse set of light curve structures and periods. Two of the objects have variability consistent with rotationally modulated variability, and an additional object could be either rotationally modulated or a ``smooth dipper." Four targets are identified as being complex dippers, and four targets have an unknown classification. The light curve of STORM 253 is unique in that it has a detected flare, a transit, and large amplitude. An additional object, STORM 201, was also identified as potentially exhibiting flares (although only STORM 253 has a high enough SNR to be reported in \textcolor{blue}{Ju et al. 2026}). The classification of their substructure is explored by \textcolor{blue}{Wilson et al. in prep}. 

Many of the light curves presented in this section are favored to be aperiodic. If there is already a transit, or transit-like event, it follows that there may be other, smaller events that were not significant enough to be identified. These rapid flux changes that occur on much shorter timescales than the large-scale modulation from the rotation of the host could cause an aperiodic kernel to be preferred over a periodic kernel. Additionally, without a full rotation period (estimated from the periodic kernel), it is difficult to discern if the portion of the light curve that we are seeing is consistent with rotationally modulated variability or not. However, in some cases, the period determined by the periodic kernel is short enough that we can phase fold the data and gauge if the light curve displays periodic behavior. For example, STORM 241 has a marginal preference for the aperiodic kernel with about 6.4:1 odds, but when the light curve is phase folded on the best-fit period result from the periodic kernel, it becomes apparent that the light curve exhibits periodic behavior. In these cases we ``overturned" the marginal Bayes Factor preference, and the phase folded light curves for these and all other marginal preferences are shown in Figures \ref{fig:masingle} and \ref{fig:maoverturned} in Appendix \ref{sec:appendix}. 

\subsubsection{STORM 58} \label{sec:storm58}

\begin{figure*}
    \centering
    \includegraphics[width=\linewidth]{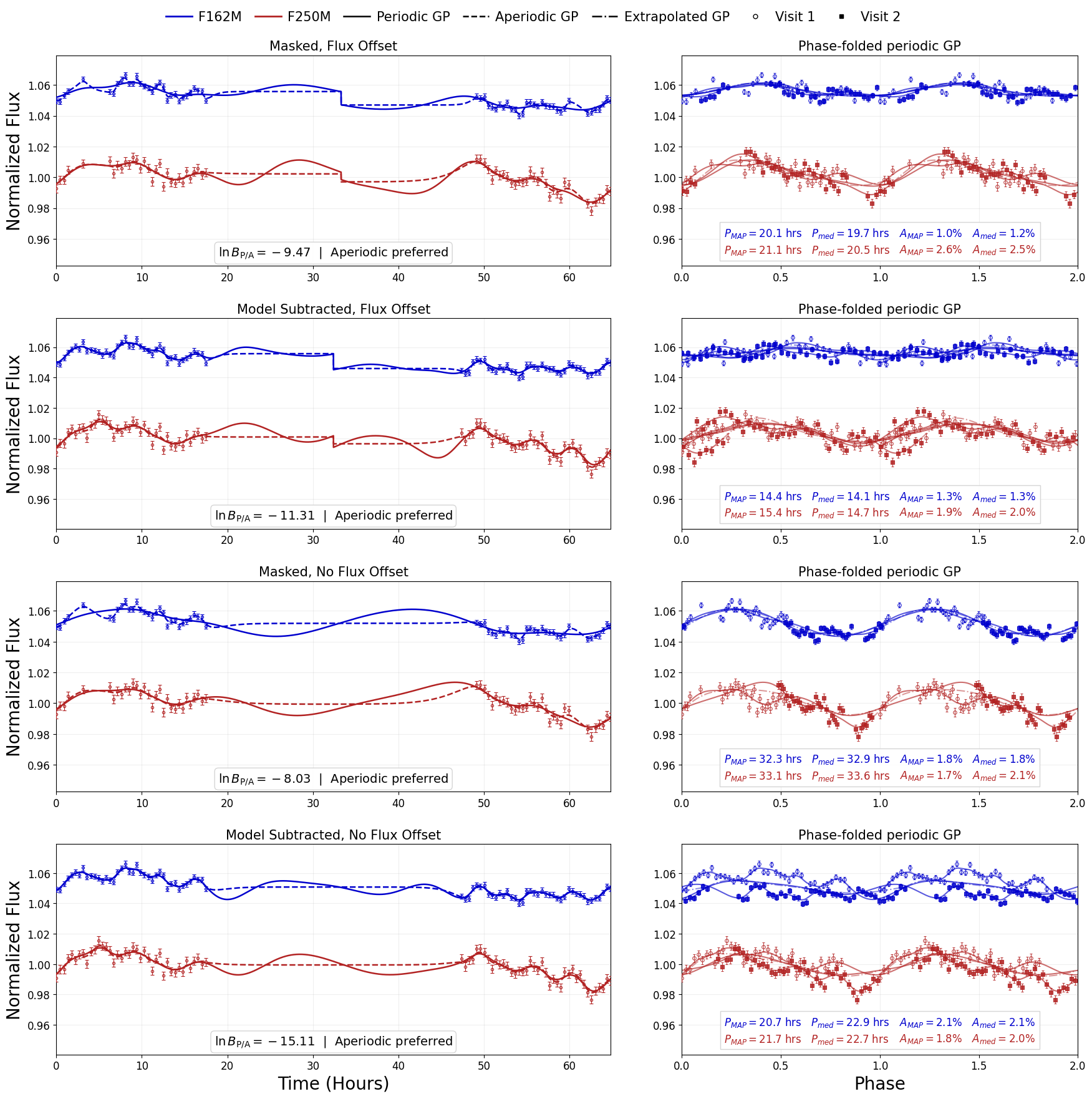}
    \caption{Comparison of the four GP-based variability models for STORM 58. The F162M and F250M bands are shown in blue and red, respectively, with each row corresponding to a different combinations of data and GP model. The left column shows the light curve with the periodic (solid) and aperiodic (dashed) GP, and the right column shows the phase folded light curve on the best-fit period. From top to bottom: transits masked with allowable flux offset, transit model  subtracted with allowable flux offset, transits masked with no allowable flux offset, transit model subtracted with no allowable flux offset. For the fits that had allowable flux offsets, the discontinuity halfway through the light curve at $\sim$32.5 h addresses the flux offset measured. The measured amplitude corrects for the measured flux offset. The best-fit periods range from 14.41 to 32.28 h and 15.40 to 33.06 h in the F162M and F250M bands, respectively, depending on the model. The median periods range from $14.12^{+1.07}_{-2.27}$ h to $32.85^{+1.95}_{-1.97}$ h in F162M and $ 14.65^{+0.99}_{-2.52}$ h to $ 33.61^{+2.47}_{-2.95}$ h in F250M, depending on the model used. Transit model from \textcolor{blue}{Vanderburg et al. (2026)}.}
    \label{fig:storm58}
\end{figure*}

Due to the four transits in the STORM 58 light curve, much of the light curve required masking, providing less information for modeling its variability and making the rotation period challenging to constrain. We attempt to model the variability in four separate ways: (1) transits masked with allowable flux offset, (2) transit model  subtracted with allowable flux offset, (3) transits masked with no allowable flux offset, (4) transit model subtracted with no allowable flux offset. In all scenarios, a variable GP is preferred over a flat line fit, and the aperiodic kernel is preferred over the periodic kernel. The initial procedure of masking transit events and fitting both bands simultaneously produced a light curve with a median period of
$19.65^{+1.35}_{-4.99}$ h and $20.48^{+1.34}_{-5.09}$ h for F162M and F250M, respectively (Figure \ref{fig:TransitingLcs} and Row 1, Figure \ref{fig:storm58}). For method (2) (Row 2, Figure \ref{fig:storm58}), we subtract the transit model presented by \textcolor{blue}{Vanderburg et al. 2026}, rather than masking the transits. The median results were consistent with the initial analysis with a median period of $14.12^{+1.07}_{-2.27}$h and $ 14.65^{+0.99}_{-2.52}$ h for F162M and F250M, respectively. Method (3) (Row 3, Figure \ref{fig:storm58}) finds a median period of $32.85^{+1.95}_{-1.97}$ h and $ 33.61^{+2.47}_{-2.95}$ h for F162M and F250M, respectively, which are inconsistent with either method (1) or method (2). Method (4) (Row 4, Figure \ref{fig:storm58}) finds $22.87^{+10.38}_{-3.57}$ h and $ 22.74^{+11.65}_{-2.91}$ h for F162M and F250M, respectively, which are consistent with both method (1) and method (3), but not method (2). 
Based on the presented GP fits, the light curves would not be classified as being consistent with rotationally modulated variability by our metric, but rather with ``unknown" mechanisms of variability. However, there is a periodicity in the light curve of STORM 58, which is most easily discernible in the phase folded light curves from Methods (1) and (3) which mask the transits instead of subtracting the transit model. Despite the periodicity, the aperiodic kernel is preferred at least in part due to the many rapid flux changes in the light curve. Considering our STORM 58 light curve shows evidence of four transits, it is certainly possible that there are other smaller bodies transiting in front of the host as well causing the additional rapid flux changes in the light curve. However, the longer, periodic signal that is found by Methods (1) and (3) could feasibly represent the rotation period of the object.  Based on this analysis, we expect the rotation period of STORM 58 to be $\gtrsim$20 h,  but this cannot be confirmed without repeated follow-up observations over a longer observational baseline.

For consistency with the methodology for all other fitted light curves, the values we report in Tables \ref{tab: Var Results Dual} and \ref{tab: Var Results Single} correspond to method (1) (Row 1, Figure \ref{fig:storm58}), which masks the transits and includes the flux offset parameter in the analysis. Additional observations will be necessary to better understand the transits themselves, confirm that the transient events are due to transiting secondary companions, and provide a longer and continuous baseline of observation to better constrain the rotation period of the object and remove the possibility of a flux calibration error between visits. 

\subsubsection{Flaring Targets}\label{sec:flares}

The analysis of the flaring objects across the sample of unsaturated objects is presented in the accompanying work \textcolor{blue}{Ju et al. 2026}. In the case of all flaring objects, the flares were masked prior to variability analysis. The masks in this work match the masks that were implemented in \textcolor{blue}{Ju et al. 2026}. This masking was done by eye, but was conservative, to ensure no remnant of the flare was interpreted as part of the underlying variability structure. One of the flaring objects, STORM 253, is also host to a candidate transit-like event centered at $\sim$56 hours (see section \ref{sec:transits} and \textcolor{blue}{Kotten et al. 2026}), and for the purposes of accurately fitting the variability, both the transit and flare were masked before fitting.

\begin{figure*}
    \centering
    \includegraphics[width=0.8\linewidth]{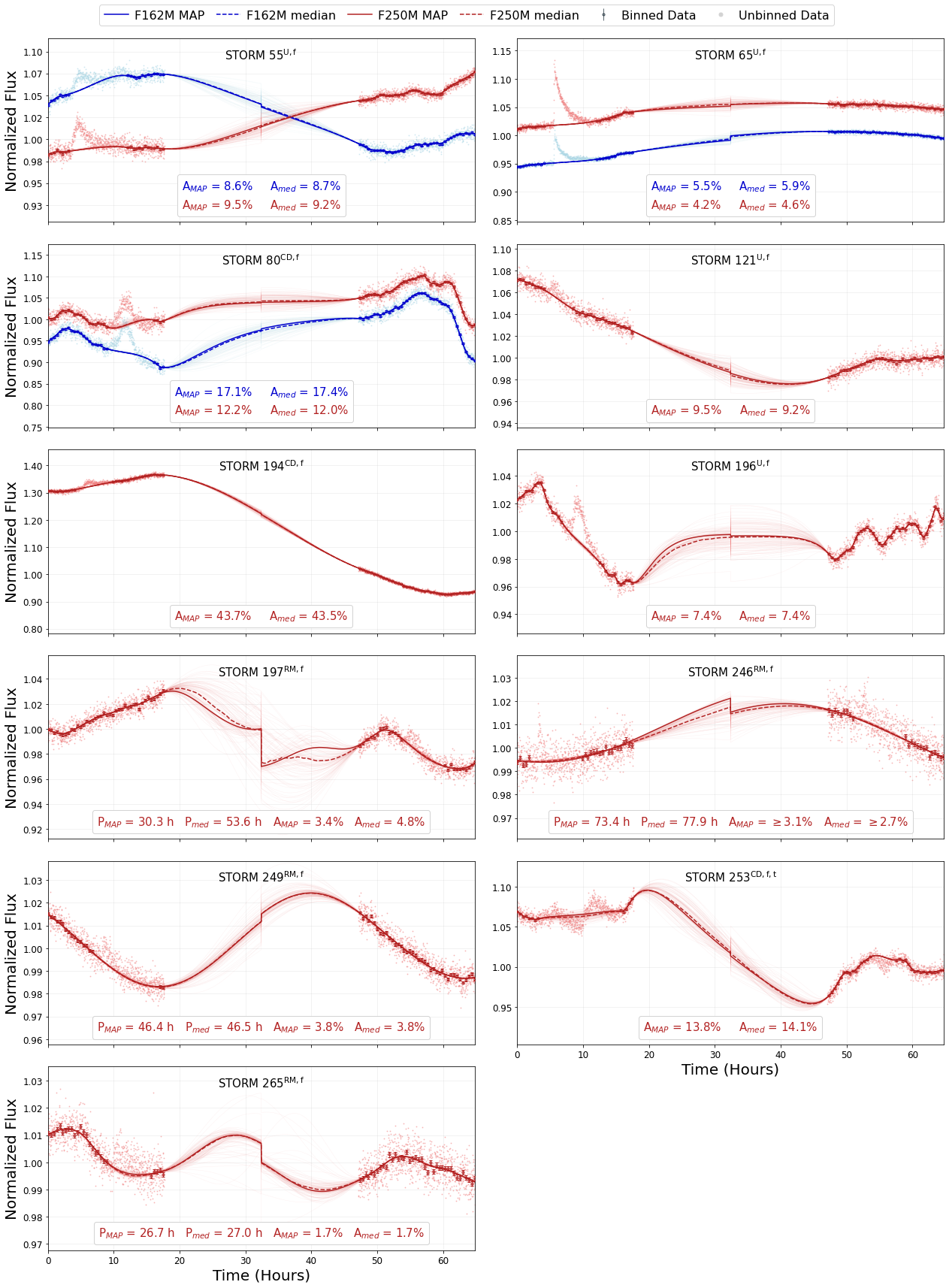}
    \caption{Light curves of all survey objects identified as flaring objects by \textcolor{blue}{Ju et al. 2026}. The solid blue line is the best-fit for the F162M band, and solid red line is the best-fit for the F250M band. The dashed blue and red lines are the median fit for the F162M and F250M band, respectively. The discontinuity halfway through the light curve at $\sim$32.5 h addresses the flux offset measured. The measured amplitude corrects for the measured flux offset.}
    \label{fig:FlaringLcs}
\end{figure*}

The light curves for all flaring objects reported in \textcolor{blue}{Ju et al. 2026 } are shown in Figure \ref{fig:FlaringLcs}. Three of the eleven flaring objects -- STORM 55, STORM 65, and STORM 80 -- were observed in both the F162M and F250M bands, and their light curves and fits are shown in blue and red, respectively. The F250M band light curves are offset by 0.2 in the dual-band plots. Four objects are identified as having variability consistent with rotationally modulated variability. Three sources are identified as ``complex dippers" (see \textcolor{blue}{Garza et al. 2026} for more). Finally, four objects in the flaring sample have classifications of ``unknown" causes of variability.
\textcolor{blue}{Wilson et al. in prep} explore differentiating flares, transits, and ``dipper" behavior for STORM 253 and one additional flaring candidate, STORM 201. Similarly to the light curves for the targets with candidate transit-like events, the light curves that had a marginal preference for the aperiodic kernel including the two sources (STORM 197 and STORM 265) for which we ``overturned'' the marginal Bayes Factor preference are shown in Figures \ref{fig:masingle} and \ref{fig:maoverturned} in Appendix \ref{sec:appendix}.

\section{Discussion}\label{sec:Discussion}

\subsection{A Mass-Period Relation into the Planetary-mass Regime}
Before this survey, approximately 100 variable substellar objects were known \citep[e.g.][]{Vos2020,Tannock2021}. In the dual-band sample, we have presented an additional 29 variable substellar sources, 14 of which we report periods for (five of which are likely planetary-mass objects $<$13$M_{\textrm{Jup}}$), and in the single-band sample from the objects of interest, an additional 15 variable substellar sources, 7 of which we report periods for leading to a significant increase in the number of variable substellar objects in the literature (and this work only analyzes a small subset of the total number of substellar sources monitored in GO~8155). We attempt to classify the nature of the variability as due to the rotation of the object itself (i.e. atmospheric variability) or another mechanism of variability. If spectroscopically confirmed, our sample includes variability measurements of one of the lowest mass substellar objects to date (STORM 78, $2.9^{+2.3}_{-1.2}M_{\textrm{Jup}}$), which is comparable in mass to the newly discovered $\beta \textrm{Pic d}$ \citep{Gibbs2026BetaPicd,Sutlieff2026BetaPicd}. 

Previous results have suggested that there is a trend between mass and rotation period for substellar objects \citep[e.g.][]{Scholz2018MassPeriod}. This relation may arise because objects in a coeval population are observed at similar evolutionary stages. For comparable angular momentum, the more massive objects (which have larger radii at young ages) are expected to rotate more slowly than their smaller and less massive counterparts \citep{2007prpl.conf..297H}.
For our $\sim$1\,Myr sample, we recover this positive correlation between mass and rotation period as in \citet{Scholz2018MassPeriod} for the objects whose variability is consistent with rotationally modulated variability and extend this relation about an order of magnitude lower in mass, and into the planetary-mass regime for the first time. Additionally, for a substellar object at a given mass the period presented in this work is about 2 times longer than the period presented in \citet{Scholz2018MassPeriod} which uses substellar objects from the Taurus star forming region. The Taurus star forming region is estimated to be 1-3 Myr \citep{BallesterosParedes2001TaurusAge,Harmann2001TaurusAge}. If Taurus is slightly older than the Trapezium region of the ONC, the substellar objects in the \citet{Scholz2018MassPeriod} sample would have had slightly longer to contract and spin up, and would explain the faster rotation periods. If the rotation rate offset between the two samples is primarily driven by age, a calibrated substellar mass-period relation could provide an independent constraint on the relative ages of substellar populations in young star forming regions.

\subsection{Irregular Variability}
For light curves with aperiodic variability, persistent atmospheric features such as magnetic spots are unlikely to be the dominant source of variability. Instead, the circum-substellar environments of these very young objects provide a plausible alternative mechanism. At these ages, many substellar objects retain circum-substellar disks \citep{Liu2003CircumsubstellarDisk}, which can produce substantial photometric variability through variable extinction and occultation by inhomogeneous disk material \citep{Scholz2009}. In particular, ``dipper'' variability, which is commonly observed in T Tauri stars \citep{Cody2014}, is characterized by transient decreases in brightness associated with circumstellar material and can be either periodic or aperiodic. If periodic, the timescale may exceed the $\sim$65 hr baseline of our observations, making it difficult to distinguish persistent disk-related modulation from aperiodic variability. Several of the objects in our sample exhibit the large amplitudes and non-smooth light-curve morphologies expected for this class of variability, although longer-baseline and multi-wavelength observations are needed to establish a disk-related origin. These objects also exhibit distinct color evolution, which is explored in detail by \textcolor{blue}{Garza et al. 2026}.

\subsection{Dual-Band Variability and Color Evolution}
\begin{figure*}
    \centering
    \includegraphics[width=\linewidth]{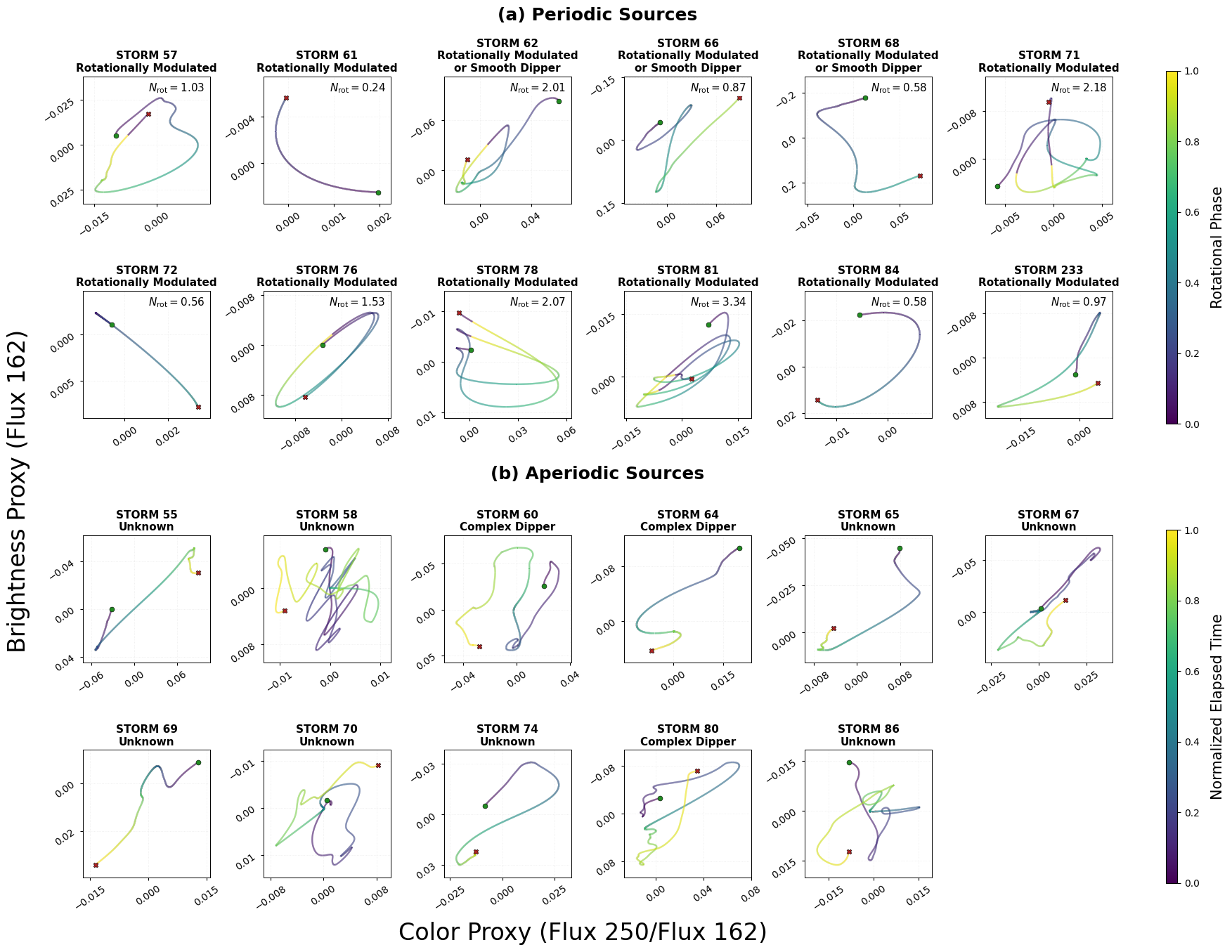}
    \caption{Color-proxy evolution for the variable objects without identified flux-calibration issues. Each panel shows the F162M flux as a brightness proxy against the F250M/F162M flux ratio as a color proxy. The curves are color-coded by phase (F250M best-fit period) for the periodic sources (a) and by normalized elapsed time for the aperiodic sources (b). Green circles mark the start of each observation and red crosses mark the end. The value of $N_{\rm rot}$ in each panel gives the number of periods covered by the observation, for the periodic sources. Objects with multi-period coverage generally occupy a similar region of color--brightness space over successive rotations but do not retrace identical trajectories.}
    \label{fig:color}
\end{figure*}

The dual-band sample provides a unique opportunity to study the evolution of the color of the variable objects across the observation. The extinction-corrected magnitudes of these objects are difficult to measure reliably because the survey field is highly nebulous and spatially inhomogeneous extinction affects the photometry. As a proxy for a color--magnitude diagram, we therefore plot the F162M flux against the F250M/F162M flux ratio, following the approach of \textcolor{blue}{Garza et al. 2026}, for each variable object without an identified flux-calibration issue in Figure \ref{fig:color}. This representation tracks how the color proxy evolves as the object brightens and fades. Objects with coverage over multiple rotations do not trace identical tracks in this space but instead tend to remain confined to a similar region while moving through different trajectories from one rotation to the next. This behavior suggests that the color evolution is linked to the measured periodicity, but that the underlying source of the variability may evolve between cycles.

For objects with less than one full observed rotation, the evolution of the object in color space appears incomplete; in these cases, the observed evolution may represent a partial segment of a repeating rotational color cycle, although additional phase coverage would be required to confirm this. The classification of the variability for each object appears to become apparent in color space as well. For example, STORM 66 shows a smooth but large evolution in color space, suggesting that it could be a ``smooth dipper." STORM 80 has a much more jagged track, which could be indicative of a ``complex dipper." Objects with variability consistent with rotationally modulated variability, such as STORM 57 or STORM 81, produce smooth, loop-like structures through color space. 

Previous studies have used dual-band observations to identify the presence of multiple atmospheric features through phase-shifts between the two light curves \citep[e.g.][]{Buenzli2012,Yang2016,McCarthy2024}. In older (and cooler) substellar objects, different photometric bandpasses observe discrete depths, and thus different structures, in the atmosphere. By eye, there are phase shifts in our dual-band periodic sample. STORM 71 (Figure \ref{fig:RM1}), STORM 81 (Figure \ref{fig:RM1}), and STORM 62 (Figure \ref{fig:RMSD}) have small phase shifts, whereas STORM 76 appears to be nearly fully out-of-phase (Figure \ref{fig:RM1}). At these hot temperatures, clouds are not expected to be the primary mechanism of variability; instead magnetic star spots are expected to drive the substellar variability. In the case that magnetic star spots are driving the substellar variability, there is no expectation for observable phase-shifts between the two bands since there is no atmospheric depth dependence to the star spot -- it is simply a region of less flux on the surface of the object. However, a phase shift implies at least two mechanisms of variability, suggesting that clouds, chemistry, or a combination of atmospheric features and circum-substellar material could be contributing to the observed variability of these substellar objects.

There are several light curves in the dual-band sample that do not show the same behavior in the F162M and F250M bands. This is intriguing because it suggests a mechanism of variability other than magnetic star spots (which would cause the same variations, but at potentially different amplitudes, across the two bands). STORM 55 is the only object in our sample which has differing long-term trends in flux (top left panel in Figure \ref{fig:FlaringLcs}). That is, from visit 1 to visit 2, the F162M band decreases, while the F250M band increases. Notably, however, the substructure in both bands is the same within each visit. STORM 60 and 80 (Figure \ref{fig:CD}) each have differences in the shape of the light curve in visit 2. STORM 60 has a sharp cusp feature that appears in the F250M light curve at $\sim$ 56 h, but is much smoother in the F162M light curve, which can also be seen as a strange diversion from the smooth loops in the color-magnitude space (Figure \ref{fig:color}). Similarly, STORM 80 has differences between the two bandpasses, most notably, a decrease in flux at the peak of its light curve in visit 2 of the F250M, however, this substructure is not apparent in the F162M light curve. This is also apparent in the color magnitude space with non-smooth evolution throughout the space (Figure \ref{fig:color}). We identify both of these objects as dippers, which are known to occasionally undergo transient color change events \citep{Bouvier1999}. The light curve and the color-magnitude morphology of these objects are analyzed and discussed more completely in \textcolor{blue}{Garza et al. 2026}.

\subsection{A Note on the Lack of Pulsation Detections}

Pulsations have been predicted, but not detected, in very young brown dwarfs \citep{2005A&A...432L..57P,2014ApJ...796..129C}. As part of this variability study, we conducted a cursory search for pulsations, and on first inspection no pulsations were found. However, we did identify a couple of cases where reflections off the dust seem to have produced modulations on timescales of approximately one hour. For example, we suspect STORM~257 (in the F250M-only sample and not presented in this work) is not a true source, but rather reflected light from a dust cloud, and this source's light curve shows modulations on a timescale of about 57\,min. A pulsation search may be explored more fully in a future paper.

\section{Conclusion}\label{sec:Conclusion}
In this paper, we present a ``first look" at the variability properties of the unsaturated sources observed in both the F162M and F250M bands from GO Program 8155 \cite{StormsarebrewingJWSTLimbach}, as well as objects of interest from the single F250M band sample.

\begin{itemize}
    \item We present a framework for identifying variable objects and measuring their light curve properties, including period and amplitude, for a sample of young substellar objects in the ONC. We classify variable objects as having variability consistent with rotational modulation (periodic variability with $<$10\% amplitude) or variability likely arising from another mechanism. The other mechanisms are classified as potentially consistent with rotationally modulated variability, or as ``smooth dippers" with periodic variability, but amplitudes $\geq$10\%, ``complex dippers" which have aperiodic variability and amplitudes $\geq$10\%, or ``unknown" which have aperiodic variability with low ($<$10\%) amplitude.
    \item Of the 36 objects in our dual-band sample, 29 are variable. Three variable objects have a flux calibration issue between visits, and therefore do not have reported periods, amplitudes, or classifications. The sample also includes three flaring objects and three objects with transit-like events. Eleven objects show variability consistent with rotational modulation. We find that an additional three variable objects may be due to rotationally modulated variability, or may be ``smooth dippers." An additional three are classified as ``complex dippers"; for the remaining nine objects of our variable sample, we are unable to discern what the cause of the variability may be.
    \item The variable objects without flux calibration issues range in mass from $2.9^{+2.3}_{-1.2}M_{\textrm{Jup}}$ to $122.5^{+72.3}_{-62.5}M_{\textrm{Jup}}$. If spectroscopically confirmed, the lowest mass object in our sample is one of, if not the, lowest mass variable substellar objects known to date.
    \item For periodic variable objects without flux calibration issues, we report median periods from $28.03^{+1.18}_{-1.01}$ (STORM 71) to $380.25^{+188.90}_{-118.79}$ (STORM 61) h in the F162M band and from $23.80^{+17.99}_{-1.01}$ (STORM 79) to $379.34^{+186.61}_{-117.12}$ (STORM 61) h in the F250M band.

    \item  For periodic variable objects, the median variability amplitudes range from $>0.78^{+0.12}_{-0.12}$\% (STORM 61) to $>41.59^{+0.98}_{-1.41}$\% (STORM 68) in the F162M band and from $0.64^{+0.34}_{-0.37}$\% (STORM 76) to $>43.25^{+1.02}_{-1.11}$\% (STORM 68) in the F250M band. For sources classified as aperiodic, we report median variability amplitudes ranging from $0.97^{+0.13}_{-0.05}$\% (STORM 77) to $17.44^{+0.81}_{-1.10}$\% (STORM 80) in the F162M band and from $2.08^{+0.66}_{-0.38}$\% (STORM 70) to $12.65^{+1.06}_{-1.13}$\% (STORM 60) in the F250M band. The detection of amplitudes below 1\% (and with $\sim$0.1\% uncertainties) demonstrates the high photometric precision achievable with JWST for young, bright substellar objects that remain extremely hot due to formation.
    \item At young ages, more massive substellar objects have larger radii than their lower-mass counterparts and are therefore expected to have longer rotation periods for comparable angular momentum. We find this relation among objects identified as having rotationally modulated variability with a trend (2.6$\sigma$) between mass and period from an MCMC linear fit, extending to about an order of magnitude lower mass objects than prior work. If this relation holds with future monitoring over a longer baseline, it will anchor the initial conditions for mass-period relation in the planetary-mass regime.
    \item We observe color modulation in the variable objects when using the F250M/F162M flux ratio as a color proxy. Objects with multi-rotation coverage generally remain within a similar color--brightness region but do not retrace identical trajectories from one rotation to the next. This suggests that the color evolution is linked to the determined periodicity of the objects, while also indicating evolution over successive cycles.
    \item Future variability studies on this data set are already underway, studying the full set of variable objects across the entire unsaturated (F250M-only) sample. From this larger sample with hundreds of objects, a more rigorous evaluation of the occurrence rate of young variable objects can be made.  
    \item The ${\sim65}$ hr baseline of these observations and the gap in the observations made it difficult to properly quantify and qualify the nature of the variability. Continuous monitoring of these young objects for hundreds of hours, such as the set of observations proposed by \citet{Tempo}, is necessary to understand the initial conditions of a unique set of objects in our universe.  
    
\end{itemize}

The results presented here demonstrate, for the first time, the feasibility of using JWST to conduct high-precision, time-domain studies of a large population of very young substellar objects. Despite the limited $\sim$65 hr baseline and gap between visits, we detect variability at amplitudes below 1\%, recover rotation periods spanning tens to hundreds of hours, and identify which objects have variability consistent with rotational modulation. These observations therefore provide a proof of concept for using time-domain observations to investigate the early rotational and atmospheric evolution of substellar objects. The full GO 8155 dataset, including the larger F250M-only sample of hundreds of sources, will enable a more rigorous measurement of the occurrence rate of variability and how variability depends on mass and other physical properties. Longer, continuously sampled observations will further distinguish persistent rotational modulation from short-timescale or aperiodic variability and improve constraints on the evolution of individual features over multiple rotations. Future surveys designed with continuous coverage and baselines matched to expected rotation rates of their targets will be particularly valuable for overcoming the flux-calibration and period-identification challenges encountered in this work. Together, these observations will enable the transition from identifying variability in individual targets to statistically characterizing the origins, evolution, and diversity of variability across the substellar population.

\section*{Data Availability} The source catalog, sky positions, and unsaturated light curves produced by this survey are available on Zenodo at \dataset[doi.org/10.5281/zenodo.24443008]{https://doi.org/10.5281/zenodo.24443008}.

\begin{acknowledgments}
This work is based on observations made with the NASA/ESA/CSA James Webb Space Telescope. The data presented in this paper were obtained from the Mikulski Archive for Space Telescopes (MAST) at the Space Telescope Science Institute. The specific GO~8155 observations analyzed can be accessed via \dataset[https://doi.org/10.17909/96w0-ds39]{https://doi.org/10.17909/96w0-ds39}. GTO~1256 JWST/NIRCam archival imaging of the ONC was used for supplemental photometry and can be accessed via \dataset[https://doi.org/10.17909/qb1v-fc62]{https://doi.org/10.17909/qb1v-fc62}.  STScI is operated by the Association of Universities for Research in Astronomy, Inc., under NASA contract NAS5–26555. Support to MAST for these data is provided by the NASA Office of Space Science via grant NAG5–7584 and by other grants and contracts. These observations are associated with program GO\,\#8155. Support for program GO\,\#8155 was provided by NASA through a grant from the Space Telescope Science Institute, which is operated by the Association of Universities for Research in Astronomy, Inc., under NASA contract NAS 5-03127.

A.M.M. thanks her family for their unwavering support throughout the preparation of this paper. A.M.M. also thanks Philip Muirhead, Patrick Tamburo, the Exo-Aimsir research group, Charlotte-Grace Touchard-Paxton, and Aleks Scholz for their help, which greatly improved this manuscript. LLMs were used to assist with troubleshooting, refining, and parallelizing existing code, as well as plotting. LLMs were used to refine and clarify text that was written by the authors.

This project has received funding from the European Research Council (ERC) project Exo-PEA (Grant agreement No. 101164652). Views and opinions expressed are however those of the author(s) only and do not necessarily reflect those of the European Union or the European Research Council Executive Agency. Neither the European Union nor the granting authority can be held responsible for them.
M.A.S acknowledges support from Trinity College Dublin via a Trinity Research Doctorate Award. M.J. acknowledges support from the NASA Wisconsin Space Grant Consortium through award \# RFP26\_9-0. M.D.F. is supported by an NSF Astronomy and Astrophysics Postdoctoral Fellowship under award AST2303911.

\end{acknowledgments}

\facilities{JWST}.

\appendix 
\vspace{-7mm}
\section{Defining the Flux Offset between Visits Prior}\label{Offsets}

We note that some light curves with no notable variability within either visit still exhibit a jump in flux between the two visits. The two visits were reduced separately and had slightly different pointings, which placed each source on different detector pixels. Residual detector-response variations, bad pixels, and differences in how point sources verses nebulosity are sampled can easily produce this observed flux offset between the visit epochs. We account for this in our variability fits by allowing a flux offset for Visit 2. Because the offset systematic should have no preference for a positive or negative offset, we constrain the allowed offset with a Gaussian prior centered around zero, with a width based on the observed distribution offsets in otherwise non-variable light curves.

\begin{figure*}[h]
\centering
\includegraphics[width=0.75\linewidth]
{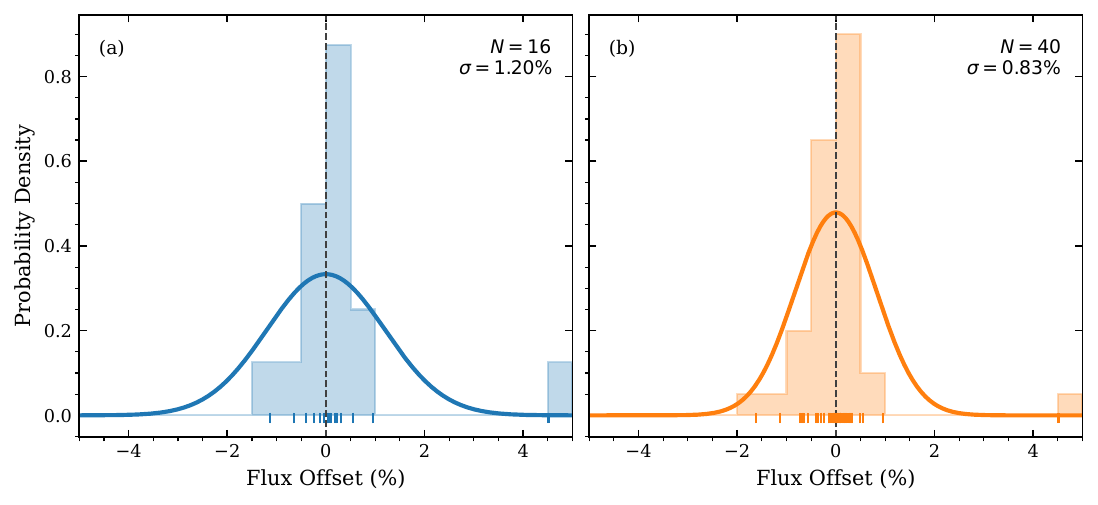}
\caption{Distribution of offsets between visits measured in non-variable light curves in the full dataset (right) and excluding sources in the high-nebulosity region (left). Solid lines show the Gaussian fits to each distribution. We use the broader distribution with $\sigma=1.2\%$ as the Gaussian prior on the flux offset between visits in the variability fits. We note that one outlier pulls the fitted Gaussian width toward higher values. We intentionally retain this point because, although large visit-to-visit offsets (e.g., $>2\%$) can generally be flagged by eye, this is not always the case, and retaining it allows the adopted prior to capture large offsets that are missed.}
\label{GaussFits}
\end{figure*}

We estimate the distribution of offsets between the two visits using only the F250M light curves that are consistent with no detectable variability within either visit. Analyzing each visit of the light curves separately, we start by calculating the point-to-point scatter, then bin the light curve by a factor of 25, and fit a linear trend to the binned data. We next  --- light curves containing known events and sources with extremely high offsets ($>5\%$). With then classify the remaining light curves as quiet if both visits have a point-to-point scatter $< 0.8\%$, the linear trend fit to the light curve is $< 0.5\%$ change in amplitude over the visit, and the scatter of the binned residuals is $<3\times$ the binned scatter. However, many light curves classified as quiet lie outside the dual-band sample region where there is higher nebulosity (\textcolor{blue}{Limbach et al. 2026}), where some detections may be dust structures not point sources. We therefore do this calculation including and excluding STORM 100--185 (roughly those within the dusty region) from our sample. 

For each selected light curve, we measure the flux offset by taking the ratio of the median flux in Visit 2 to the median flux in Visit 1. The resulting offset distributions are shown in Figure~\ref{GaussFits}. Both are concentrated near zero, with most offsets smaller than 0.5\%, although some sources do exhibit offsets of several percent. The distributions have scatter of 0.8\% (including the sources in the region of high nebulosity) or 1.2\% (excluding them). We adopt the higher scatter value (1.2\%) for the Gaussian prior we impose on allowed offsets in our variability fit. We note that while this should account for uncertainties do to small offsets in our fits, larger ($>$several percent) offsets that really are not well described by the Gaussian cannot be easily accounted for. However, such large offsets are typically apparent by eye and we flag, and generally exclude, these sources manually.

\section{Light Curves Variable Objects with Marginal Preference Between GPs}\label{sec:appendix}

Light curves and the associated phase-folded light curves for objects with a marginal preference for aperiodic variability.

\begin{figure*}
    \centering
    \includegraphics[width=0.95\linewidth]{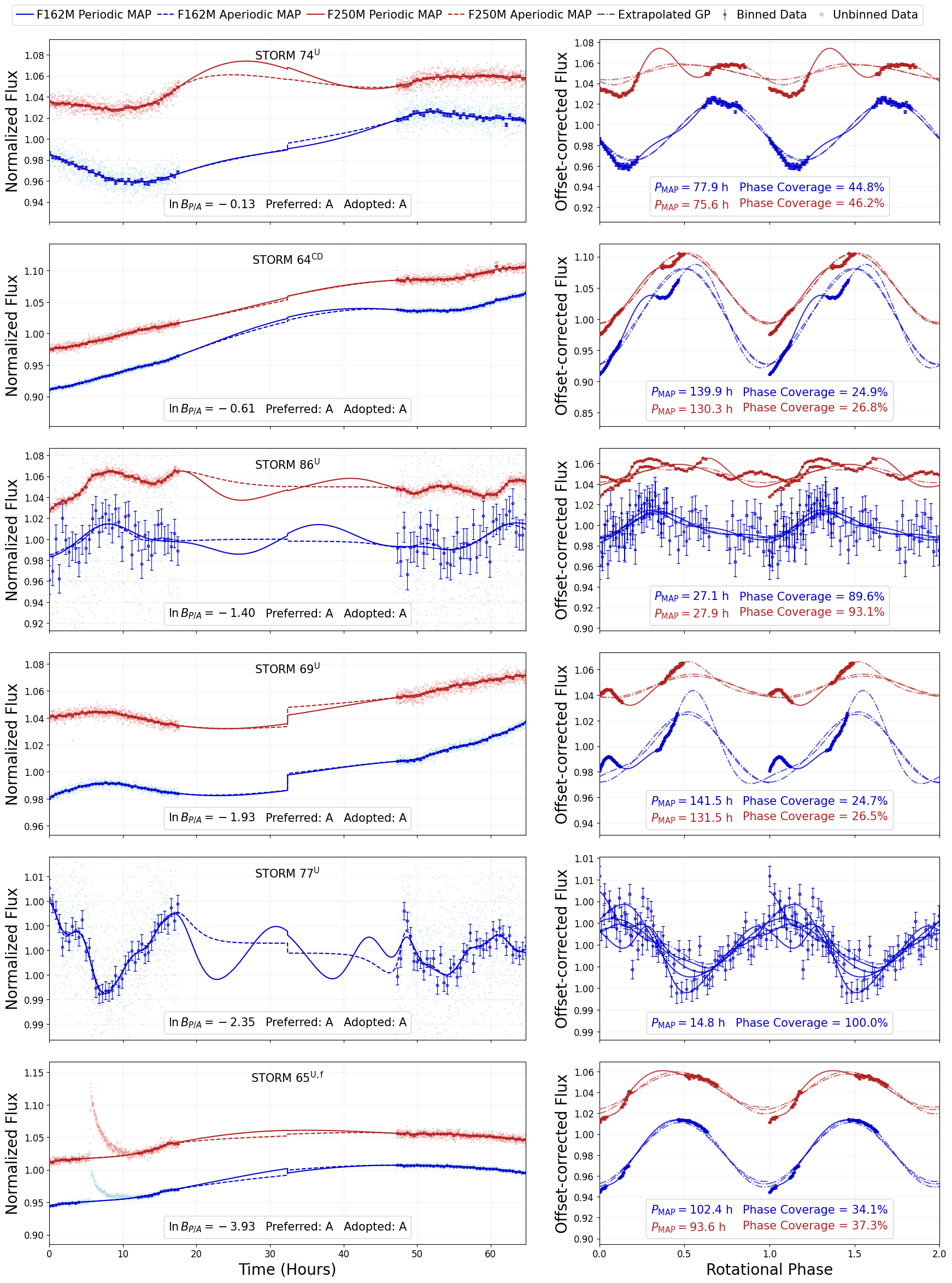}
    \caption{\textbf{Left:} Light curves for the dual-band objects that have a marginal preference for the aperiodic kernel. The left column shows the unbinned data, binned data, and the best-fit periodic (solid) and aperiodic (dashed) GP in both the F162M (blue) and F250M (red) bands. The inset text box gives the Bayes factor, the preferred kernel, and the adopted kernel. \textbf{Right:} Phase folded light curve on the best-fit rotation period for the periodic kernel. The text box gives the best-fit period and the fraction of rotational phase that was covered by the observations.}
    \label{fig:ma}
\end{figure*}

\begin{figure*}
    \centering
    \includegraphics[width=0.9\linewidth]{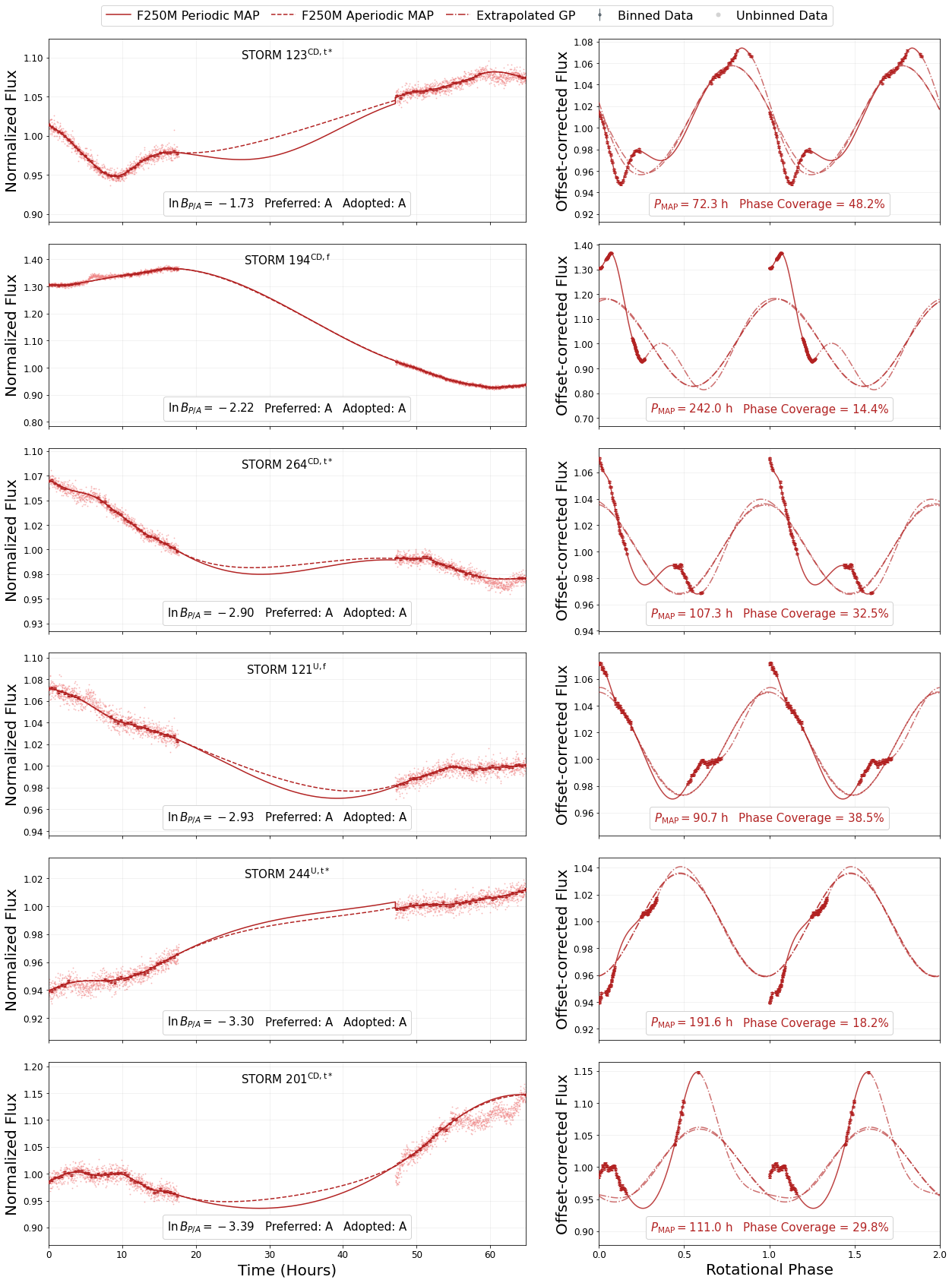}
    \caption{Same as Figure \ref{fig:ma}, but for the single-band (F250M only) objects of interest that show a marginal preference for the aperiodic kernel.}
    \label{fig:masingle}
\end{figure*}

\begin{figure*}
    \centering
    \includegraphics[width=0.95\linewidth]{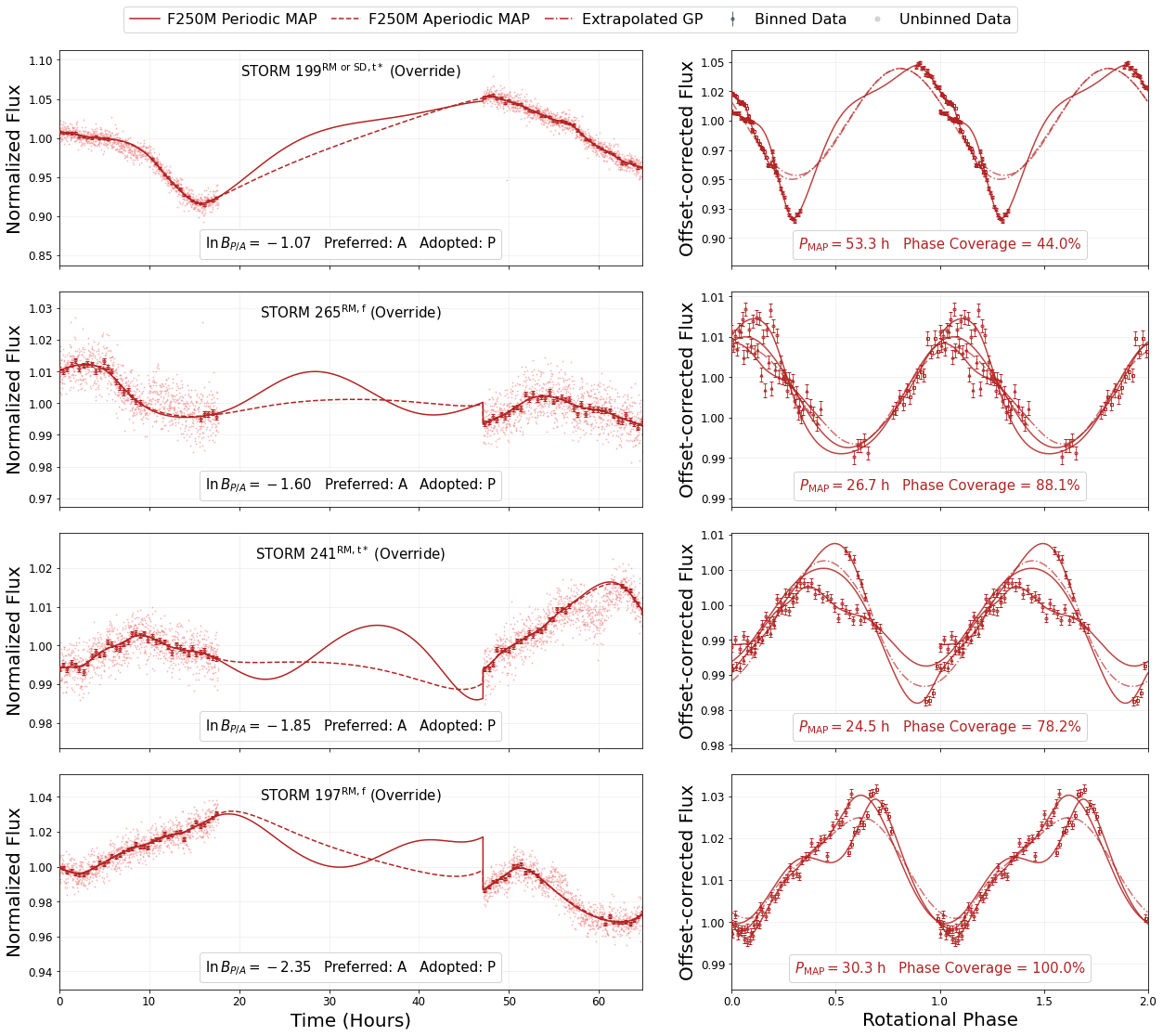}
    \caption{Same as Figure \ref{fig:masingle}, but for the objects of interest where we ``overturned'' the Bayes Factor preference because it was marginal and adopted the periodic kernel based on visual inspection.
    }
    \label{fig:maoverturned}
\end{figure*}

\bibliography{main}{}
\bibliographystyle{aasjournalv7}
\end{document}